\documentclass[12pt,journal,onecolumn,draftclsnofoot]{IEEEtran}
\usepackage{amsmath,amssymb,mathtools,booktabs,array,graphicx,microtype}

\usepackage{amsthm}
\usepackage{xcolor,cite,needspace}
\definecolor{ink}{HTML}{184E68}
\usepackage[colorlinks=true,linkcolor=ink,citecolor=ink,urlcolor=ink,
 bookmarksnumbered=true,pdfauthor={},pdfsubject={Version 16, consolidated source},
 pdftitle={A Recursive Characterization of Age of Information in G/G/1/C Queues}]{hyperref}
\ifdefined\ShowRevisions
  \newcommand{\rev}[1]{{\normalfont\bfseries\boldmath #1}}
\else
  \newcommand{\rev}[1]{#1}
\fi
\allowdisplaybreaks[1]
\newtheorem{thm}{Theorem}
\newtheorem{lem}{Lemma}
\newtheorem{prop}{Proposition}
\newtheorem{cor}{Corollary}
\newcommand{\E}{\mathbb E}
\newcommand{\PP}{\mathbb P}

\theoremstyle{remark}
\newtheorem{rem}{Remark}

\newcommand{\Bin}{\operatorname{Bin}}
\newcommand{\ep}{\mathbb E^{\rm p}}
\newcommand{\pa}{\mathbb P^{\rm a}}
\newcommand{\ea}{\mathbb E^{\rm a}}
\newcommand{\pp}{\mathbb P^{\rm p}}
\newcommand{\one}{\mathbf 1}
\newcommand{\law}{\mathcal L}
\newcommand{\barF}{\overline F}
\newcommand{\dtv}{d_{\rm TV}}

\title{A Recursive Characterization of\\Age of Information in $G/G/1/C$ Queues}
\author{Daming Cao}
\date{}
\begin{document}
\maketitle
\begin{abstract}
\rev{We characterize the stationary age of information in a slotted first-come, first-served $G/G/1/C$ queue with blocking. Arrival gaps and service times form independent sequences of independent, identically distributed positive integers with finite means. A packet's position at a departure fixes the number of services remaining before delivery. This yields a backward recursion for its age transform. A second recursion retains the residual arrival time jointly with age when the packet is last in line and can leave the server idle. Together, the recursions determine the full stationary age distribution. The residual-time representation may be countably infinite. If either input has a rational probability generating function, the characterization has a finite-dimensional form. We specify the data from the other input needed to evaluate age probabilities through a prescribed threshold and provide certified approximation bounds when neither input is rational. The same characterization supports capacity selection. A workload comparison reduces optimization to a finite candidate set for each fixed threshold, and for mean age under finite second moments, after the cases in which all capacities tie are handled directly. For geometric inputs below saturation, the optimal capacity grows linearly with the threshold, with a logarithmic correction. Further tail comparisons identify conditions for capacity one to be eventually optimal and conditions forcing every sequence of minimizing capacities to diverge.}
\end{abstract}

\section{Introduction}
A status update can lose its value while waiting for transmission. Providing more storage reduces the loss of arriving updates, but also allows a fresh update to wait behind more unfinished work. To choose the storage capacity, one therefore needs to characterize the freshness of the delivered information at each capacity. The age of information measures the time elapsed since generation of the most recently delivered update \cite{survey}. Its stationary distribution determines both the mean age and the probability that a prescribed age threshold is exceeded. These two criteria can favor different capacities.

We study a slotted, first-come, first-served queue with independent renewal arrivals and independent, identically distributed service times. The capacity $C$ includes the packet in service, and an offer finding $C$ residents is discarded. The central objective is an exact characterization of the stationary age distribution for arbitrary finite $C$. We then use this distribution to minimize mean age or the probability of an age violation over all positive integer capacities.

\rev{General occupation identities recover the stationary age law from the delay of a delivered update and the peak age reached before the next delivery \cite{inoue,kosta}. That peak combines the delivered delay with the following interdelivery interval, so its distribution depends on their joint behavior. In a finite queue, a long service delays the packets already present and changes which later offers are admitted. Each refused offer still renews the arrival process. Thus, when a delivery leaves the system empty, the time to the next offer can depend on the age of the packet just delivered. Tracking all resident timestamps together would retain this dependence, but couples the calculation across queue positions.}

The structure of first-come, first-served service permits a smaller description. At each departure, every surviving packet moves one position toward delivery. Counting the delivered packet as position zero, a packet seen at position $j$ needs exactly $j$ more services, regardless of later arrivals. Its age transform can be propagated backward from the last position to the monitor. An idle interval after its delivery is possible only if the packet has nobody behind it. This gives a second recursion that retains age jointly with the residual arrival time only in that case. The ordinary queue balance still tracks the arrival clock, while the age calculation avoids the joint timestamps of all residents.

\rev{A finite buffer bounds the number of packets, while an unbounded renewal duration can still require a countable residual-time description. After establishing the recursion, we therefore ask when that remaining description can be made finite and what input data its evaluation requires.}

\subsection{Main contributions}
The main contributions are as follows.
\begin{enumerate}
\item \emph{We determine the full age distribution by two backward recursions.} For independent positive-integer gaps and services with finite means, the calculation uses $C$ updates of an age transform and a row that records age together with the residual arrival time. The local inputs are obtained by following offers during a single service. \rev{This gives an explicit characterization for the stated renewal model, including unbounded supports and periodic inputs. Blocking permits a stationary characterization even when the average offered work exceeds the server's processing capacity.}

\item \rev{\emph{We obtain finite computations and certified approximations.} A rational probability generating function for either input gives a finite-dimensional calculation. Observing departures retains the arrival clock, whereas observing offers retains the service clock. At a prescribed threshold, the other input enters through one matrix average, its mean and finitely many probabilities. We identify these data and give approximation bounds when neither generating function is rational. The mean is finite exactly when both input second moments are finite, and a separate remainder estimate controls its approximation.}

\item \rev{\emph{We reduce global capacity optimization to a finite candidate set.}} Computing each age law leaves infinitely many possible capacities to compare. We resolve this by a finite workload process whose cost bounds every queue above a candidate capacity from below. The resulting exclusion test terminates for each fixed age threshold under finite first moments, and for mean age under finite second moments, with the cases in which all capacities tie handled directly. Exact cost comparisons identify every minimizer, while refinable certified intervals give a capacity within any prescribed additive error.

\item \emph{We show how the input tails affect capacity selection.} For geometric inputs below saturation, the least optimal capacity grows linearly with the age threshold and has a logarithmic correction. Further tail comparisons give conditions for capacity one to be eventually optimal and conditions forcing every sequence of optimal capacities to diverge. Thus a finite search at each threshold can coexist with an unbounded sequence of optimizing capacities.
\end{enumerate}

\subsection{Relation to existing age analyses}
\rev{Renewal methods evaluate age in bufferless and replacement systems under general input laws \cite{soysal,champati}, and Markov-renewal methods treat blocking and replacement under Poisson input \cite{kesidis}. In discrete time, elapsed-age states track the monitor and resident packets jointly \cite{zhang}. Distributional results include Bernoulli arrivals with general service and no waiting place \cite{xu25}, and preemptive $G/G/1/1$ and nonpreemptive $G/\mathrm{Geo}/1/1$ queues \cite{zhang26}. The packet-order recursion addresses the dependence arising when every admitted update is retained in FCFS order and the number of waiting places is arbitrary.}

\rev{Finite descriptions of residual durations provide another computational tool. A phase-type duration is an absorption time of a Markov chain with finitely many transient states, so its current phase records the information needed to continue its evolution. Such models support age calculations for continuous-time $PH/PH/1/1$ and $M/PH/1/2$ families \cite{akar}, and for discrete-time Bernoulli-input systems with discrete phase-type (DPH) service \cite{akar21}. More general finite linear representations of duration laws are classical \cite{maier,greeuw,berstel}. Section~\ref{sec:compute} explains how they retain the residual-time and timestamp information needed by the present recursion. Related finite-buffer analyses determine occupancy and residual durations \cite{finite,herrmann}, and matrix methods solve the discrete Lindley workload recursion for matrix-geometric inputs \cite{lindley}.}

\rev{Buffer size, deadlines and packet replacement have been studied jointly \cite{kam}, and geometric finite-capacity age calculations are reported in \cite{entropy}. Our capacity analysis keeps FCFS blocking fixed and compares all positive integer capacities. The common workload bound provides a stopping criterion for the search over all capacities. For geometric inputs, the age characterization also yields the growth rate of the optimizing capacity as the threshold increases.}

\subsection{Organization}
Section~\ref{sec:model} defines the queue and the two performance criteria. Section~\ref{sec:order} derives the exact recursion, and Section~\ref{sec:compute} explains its evaluation. Section~\ref{sec:choice} gives the global capacity search. Section~\ref{sec:scaling} studies increasing thresholds, and Section~\ref{sec:examples} presents the examples and numerical results. The appendices establish stationary sampling, finite representations, error bounds and the capacity comparisons.

\section{System Model and Age Criteria}\label{sec:model}
\subsection{Queueing model and observation convention}
At an integer boundary $t$, first complete any service due and record the age at the monitor. Then process an offered update, if present, with timestamp $t$. Admit it if fewer than $C$ packets remain and discard it otherwise. The server works during $(t,t+1]$ whenever the system is nonempty. Service is nonpreemptive and first-come, first-served (FCFS). The capacity includes the packet in service. In particular, $C=1$ permits no waiting.

The gaps between successive offers are independent copies of a positive integer $X$. The service requirements are independent copies of a positive integer $T$, independent of all gaps. We use $G/G/1/C$ for this renewal model. Write
\[
 p_x=\PP(X=x),\quad g_t=\PP(T=t),\qquad F(z)=\E z^X,\quad G(z)=\E z^T.
\]
Assume $\mu_X=\E X<\infty$ and $\mu_T=\E T<\infty$. An admission is a successful offer. Every admitted update remains in the system until delivery, and deliveries preserve generation order. The admission and delivery rates are equal because at most $C$ packets are outstanding. Denote this common rate by $\lambda_C$.

\subsection{Stationary age and performance criteria}
For the $i$th admitted update let $A_i$ be its generation time and $D_i$ its delivery time. At a boundary $s$ the monitor observes
\[
 \Delta_C(s)=s-\max\{A_i:D_i\le s\}.
\]
We use the stationary time-average law selected by starting empty at an offer, omitting the initial interval before the first delivery. Appendix~\ref{app:exist} establishes its existence without a load restriction. This convention also covers periodic inputs, for which the initial alignment can select a stationary class.

Let $\Delta_C$ have this law. The primary target is its probability generating function (PGF)
\begin{equation}\label{eq:goal}
 H_C(z)=\E z^{\Delta_C},\qquad p_{\Delta,C}(k)=[z^k]H_C(z)\quad(k\ge1),
\end{equation}
where $[z^k]$ denotes coefficient extraction. We evaluate $H_C$ at $0<z<1$ and use limits at the endpoints. The two objectives for capacity selection are the strict violation probability at an integer threshold $h\ge0$ and the mean age,
\begin{equation}\label{eq:cost}
 V_C(h)=\PP(\Delta_C>h)=1-\sum_{k=1}^h p_{\Delta,C}(k),\qquad
 \bar\Delta_C=\sum_{h\ge0}V_C(h)=H'_C(1-).
\end{equation}
The mean may be infinite.

\subsection{The information needed at a delivery}
To recover the time-average law, consider the age displayed between two deliveries. Let $B_i=D_i-A_i$ be the delay of packet $i$, and let $Y_i=D_{i+1}-D_i$ be the following delivery interval. Denote by $I_i$ the idle time between delivery $i$ and the start of service for packet $i+1$. The interval is $Y_i=I_i+T_{i+1}$, where $T_{i+1}$ is fresh and independent of $(B_i,I_i)$. This independence follows by drawing an unstarted service requirement only when its packet reaches the server.

We write $\ep$ for sampling once per admitted packet, equivalently once per delivery in packet order, and $\ea$ for sampling once per offer. Their probability symbols are $\pp$ and $\pa$. Ordinary expectation $\E$ refers to the input laws or to the stationary time-average law as indicated by its argument. Packet sampling gives equal weight to each delivery even when some delivered packets remain displayed longer than others.

For an integer $k\ge0$ define $[k]_z=\sum_{v=0}^{k-1}z^v$, with $[0]_z=0$, and put $U_Z(z)=\E[Z]_z$ for a positive integer duration $Z$. \rev{Thus $U_Z(z)=\sum_{k\ge0}\PP(Z>k)z^k=(1-\E z^Z)/(1-z)$; in particular, $U_T(z)=(1-G(z))/(1-z)$.} During the $Y_i$ boundaries from $D_i$ through $D_{i+1}-1$, the displayed age is $B_i,\ldots,B_i+Y_i-1$. Write $T'$ for the next service requirement. Suppressing the packet index and using $[I+T']_z=[T']_z+z^{T'}[I]_z$ gives
\begin{equation}\label{eq:first}
 H_C(z)=\lambda_C\ep\!\left[z^B[Y]_z\right]
 =\lambda_C\left\{U_T(z)\ep z^B+G(z)\ep\!\left[z^B[I]_z\right]\right\}.
\end{equation}
Here $\lambda_C^{-1}=\ep Y=\mu_T+\ep I$. The age law therefore requires two quantities. The first is the transform of the delivered delay. The second weights that delay by the idle interval following the same packet. The latter retains the dependence that two separate marginals would lose. Section~\ref{sec:order} computes both quantities by following queue positions.

For later use, write $L_i=A_{i+1}-A_i$ for the next admission gap. FCFS gives $I_i=(L_i-B_i)^+$, where $x^+=\max(x,0)$. \rev{For any positive integer duration $Z$, let $\barF_Z(k)=\PP(Z>k)$ and $f_Z(k)=\E(Z-k)^+=\sum_{v\ge k}\barF_Z(v)$. The integrated tail $f_Z(k)$ measures the expected duration beyond $k$. It enters both the truncation error and the probability of observing a large age.}

\section{Exact Characterization by Packet Order}\label{sec:order}
The occupation identity \eqref{eq:first} reduces the problem to the delivered delay and the idle time that follows it. We compute these quantities by a recursion over positions at departures. A surviving packet advances exactly one position after each service. Later arrivals can change whether it is last in line, while leaving its number of remaining services unchanged.

\subsection{Two quantities at each position}
\rev{Observe the system immediately after a completion and before the offer decision at the same boundary. Write $N$ for the number left, so $0\le N<C$. The arrival clock records when the next offer is due. One clock step processes the decision at the current boundary and advances to the next boundary. Write $Q$ for a step with no offer and $q\alpha$ for a step with an offer, where $q=(I-Q)\one$, $I$ is the identity matrix and $\one$ is a column of ones. We first use the physical countdown representation, valid for every gap law,}
\[
 \alpha_r=p_r,\qquad Q_{r,s}=\one_{\{r\ge2,\,s=r-1\}},\qquad r,s\ge1 .
\]
\rev{State $r$ places the next offer $r-1$ slots away. If $r\ge2$, there is no offer now and the next boundary has state $r-1$. If $r=1$, an offer occurs now, even when the queue is full. The following gap is fresh, so the clock at the next boundary has row $\alpha$. Let $\pi_n$ be the joint row of $N=n$ and the clock at a typical departure. Rows at a fixed occupancy have total mass equal to that occupancy probability.}

At a departure call the delivered packet position $0$ and the waiting packets positions $1,\ldots,N$. The age of a packet here is the time since its own generation, including any waiting. Write $Z_j$ for this age and $\Phi$ for the arrival clock. Define the scalar and row
\[
 a_j(z)=\ep[z^{Z_j}\one_{\{N\ge j\}}],\qquad
 (e_j(z))_r=\ep[z^{Z_j}\one_{\{N=j,\,\Phi=r\}}].
\]
A missing position contributes zero. The event $N=j$ in $e_j$ means that the packet has nobody behind it. \rev{These transforms are unnormalized: $a_j(1)=\pp(N\ge j)$ and $e_j(1)\one=\pp(N=j)$. Define $b_j$ and $d_j$ by the same expectations restricted to packets first seen at the current departure. Such packets were admitted since the preceding departure observation, including the admission that initiates service after an empty departure.} The four quantities differ in only two respects.
\begin{center}
\small
\begin{tabular}{@{}lll@{}}
\toprule
Packets counted & Age transform & Last packet, with arrival clock\\
\midrule
All packets at position $j$ & $a_j(z)$ & $e_j(z)$\\
New packets at position $j$ & $b_j(z)$ & $d_j(z)$\\
\bottomrule
\end{tabular}
\end{center}
Section~\ref{sec:local} constructs $\pi_n,b_j,d_j$ directly from the input laws by following a single service. Once these local quantities are known, the following recursion recovers the age law.

\Needspace{13\baselineskip}
\begin{thm}[Backward recursion]\label{thm:order}
For every finite $C$, initialize $a_C=0$ and $e_C=0$. For $j=C-1,\ldots,0$, evaluate
\begin{equation}\label{eq:back}
 \boxed{\quad a_j(z)=b_j(z)+G(z)a_{j+1}(z),\qquad
 e_j(z)=d_j(z)+e_{j+1}(z)G(zQ).\quad}
\end{equation}
Here $G(D)=\sum_{t\ge1}g_t D^t$ for a matrix $D$. Set
\begin{equation}\label{eq:idle}
 \ell(z)=\sum_{u\ge0}z^u Q^{u+1}\one,\qquad
 \overline Y_C=\mu_T+\pi_0\ell(1).
\end{equation}
Then $\lambda_C=1/\overline Y_C$ and
\begin{equation}\label{eq:monitor}
 \boxed{\displaystyle H_C(z)=\frac{a_0(z)U_T(z)+G(z)e_0(z)\ell(z)}{\overline Y_C}.}
\end{equation}
In particular, $a_0(z)=\ep z^B$ and $e_0(1)=\pi_0$.
\end{thm}
\begin{proof}
A packet at position $j$ has either just entered or survived from position $j+1$ at the preceding departure. In the second case its age increases by one fresh service, independent of its earlier age. Stationarity at departures therefore gives $a_j=b_j+G(z)a_{j+1}$.

For an inherited packet to remain last, it must already have been last at the preceding departure. At that time the queue contained exactly $j+1\le C-1$ packets. The first offer during the next service would enter and remain behind the tagged packet. The event of no offers during $t$ decisions, retaining the final clock, has matrix $Q^t$. Averaging $z^tQ^t$ over the service duration gives the second recursion. The boundary condition follows because position $C$ cannot exist just after a departure.

Idle time is zero when $N>0$. When $N=0$, its conditional survival probability at $u\ge0$ is the corresponding entry of $Q^{u+1}\one$. Consequently,
\[
 \ep\!\left[z^B[I]_z\right]=e_0(z)\ell(z),\qquad
 \ep I=\pi_0\ell(1).
\]
Substitution in \eqref{eq:first} proves \eqref{eq:monitor}. The same conditional calculation recovers the joint transform, for $0<w<1$,
\[
 \ep\!\left[z^B w^Y\right]
 =G(w)\{a_0(z)-(1-w)e_0(z)\ell(w)\}.
\]
The weighted idle mean is finite by Appendix~\ref{app:exist}.
\end{proof}

Expanding \eqref{eq:back} makes the role of position explicit,
\[
 \ep z^B=\sum_{j=0}^{C-1}b_j(z)G(z)^j,\qquad
 \ep\!\left[z^B[I]_z\right]=\sum_{j=0}^{C-1}d_j(z)G(zQ)^j\ell(z).
\]
A packet first seen at position $j$ needs exactly $j$ more services. It can contribute idle time after delivery only if it is last and no offer occurs during those services. Thus we only need to compute $b_j$ and $d_j$ at the first departure that sees the packet.

\subsection{Computing the local terms from one service}\label{sec:local}
\rev{It remains to determine the age and clock at the first departure that sees a newly admitted packet. A service of length $t$ contains $t$ offer decisions, from its starting boundary through the boundary just before completion. The offer at the completion boundary is processed after the departure observation. During these $t$ decisions no packet departs, so only occupancy and the arrival clock are needed. Add a state $\star$ for the offer that initiates service after an empty departure, including the case of zero idle time. With $M=Q+q\alpha$, the nonzero blocks of the single-decision matrix $S$ are}
\begin{equation}\label{eq:decision}
 S_{\star,1}=\alpha,\qquad S_{n,n}=Q,\quad S_{n,n+1}=q\alpha\quad(1\le n<C),
 \qquad S_{C,C}=M .
\end{equation}
The first decision from $\star$ admits the initiating packet and resets the arrival clock. An initiating service of length $t$ has $t-1$ further decisions. A busy start has $t$ ordinary decisions. Averaging over $t$ and then removing the completing packet gives the departure balance
\begin{equation}\label{eq:balance}
 \xi=(\pi_0\one,\pi_1,\ldots,\pi_{C-1},0),\qquad
 \pi_k=[\xi G(S)]_{k+1},\qquad \sum_{k=0}^{C-1}\pi_k\one=1 .
\end{equation}
\rev{Brackets select a block. The shift from $k+1$ to $k$ removes the completing packet. When an empty queue next admits an update, that offer renews the arrival clock. Its contribution to $\xi$ therefore uses only the mass $\pi_0\one$. The preceding idle interval is accounted for separately by $e_0(z)\ell(z)$ in \eqref{eq:monitor}. The first departure starting empty is obtained from the point mass at $\star$ in the same way. Averaging the first $n$ iterated rows and letting $n\to\infty$, that is, taking Ces\`aro averages, selects the specified law even for periodic inputs.}

Let $h_0$ indicate $\star$ and, for $1\le j<C$, let $h_j$ equal $q$ in block $j$ and zero elsewhere. Then $w_{uj}=\xi S^{u-1}h_j$ is the probability of admitting behind $j$ packets at decision $u$ if service lasts that long. The packet is $t-u+1$ slots old when the service ends and it then occupies position $j$. Hence
\begin{align}
 b_j(z)&=\sum_{t\ge1}g_t\sum_{u=1}^t w_{uj} z^{t-u+1},\label{eq:b}\\
 d_j(z)&=\sum_{t\ge1}g_t\sum_{u=1}^t w_{uj} z^{t-u+1}\alpha M_j^{t-u},
 &M_j&=\begin{cases}Q,&j<C-1,\\ M,&j=C-1.\end{cases}\label{eq:e}
\end{align}
For $j<C-1$, a later offer would enter behind the new packet, so remaining last requires $Q$. At $j=C-1$, its admission fills the queue. Later offers are refused and renew the clock, requiring $M$. This includes $C=1$. The sums converge by nonnegativity and finite mean service. As a normalization check, $\sum_j b_j(1)=1$ since each admission is counted once and admission and departure rates coincide.

The calculation is now specified by the input laws. Solve the count-and-clock balance \eqref{eq:balance}, form the local contributions \eqref{eq:b}--\eqref{eq:e}, and apply the $C$ updates in \eqref{eq:back}. Each update needs one scalar and one clock row. The remaining issue is whether that row has a finite representation.

\section{Finite Computation and Approximation}\label{sec:compute}
Section~\ref{sec:order} characterizes the age law for the full renewal model. Its $C$ backward steps still involve a potentially infinite arrival-clock row. We first show when a finite representation gives exact transform values and age probabilities. We then bound the error of a finite computation for the remaining input laws.

\subsection{Finite representations of a residual time}\label{sec:representation}
\rev{To make the arrival-clock row finite, we represent its residual-duration law by finitely many linear coordinates. A PGF is rational if it is a ratio of two polynomials. For a duration $Z$, a finite representation uses a row $\alpha$, a matrix $Q$ and a column $q=(I-Q)\one$ such that}
\[
 \PP(Z=k)=\alpha Q^{k-1}q,\qquad
 \alpha\one=1,\qquad k\ge1 .
\]
\rev{The matrix $Q$ has spectral radius below one. A positive-integer law admits such a representation exactly when its PGF is rational. Lemma~\ref{lem:rank} in Appendix~\ref{app:linear} gives the construction and minimum dimension, using the classical linear realization principle \cite{berstel}.}

\rev{The distinction between linear coordinates and probabilities matters here. A DPH duration is the time to absorption in a finite Markov chain. Its initial row $\alpha$ is nonnegative, and $Q$ is nonnegative with row sums at most one \cite{akar21,greeuw}. Rational PGFs also include laws for which a finite representation requires signed coordinates \cite{maier,greeuw}. The represented duration probabilities remain nonnegative. In either case multiplication by $Q$ continues the duration without an event, and $q\alpha$ records an event followed by a fresh duration. Appendix~\ref{app:linear} verifies these identities by reconstructing the physical residual probabilities. This allows the same queue recursion to use either a Markov phase description or a finite linear one.}

\subsection{Two finite evaluations of the age law}\label{sec:finite}
At a departure the next service is fresh, so only the arrival clock is residual. At an offer the next gap is fresh, so only the service clock is residual. The rational input therefore determines which observation epoch gives a finite calculation.

\begin{thm}[Finite evaluation]\label{thm:finite}
Suppose either input has a rational PGF. Then the following finite-dimensional calculations determine $\lambda_C$ and $H_C(z)$ for each $0<z<1$.
\begin{enumerate}
\item If $F$ has a minimal $d$-coordinate residual representation, solve the $Cd$-coordinate departure balance \eqref{eq:balance}. Use the local terms \eqref{eq:b}--\eqref{eq:e} and the backward recursion \eqref{eq:back}.
\item If $G$ has a minimal $d$-coordinate residual representation, solve the $Cd$-coordinate post-offer balance below. Only the full level needs an age row, of length $d$. Use \eqref{eq:retained} and \eqref{eq:service}.
\end{enumerate}
The other input can have any positive-integer law of finite mean. \rev{Its required data are the mean and finitely many PGF values, possibly at complex arguments of modulus at most one, together with derivatives only at points strictly inside the unit disk.} Given these data exactly, the resulting age transform is exact.
\end{thm}

\subsubsection{A rational arrival law}
Use the finite arrival representation in the departure balance of Section~\ref{sec:order}. To evaluate the local sums without an infinite sum over service lengths, define the upper-right block
\begin{equation}\label{eq:block}
 {\cal G}(R,B)=\left[G\!\begin{pmatrix}S&R\\0&B\end{pmatrix}\right]_{12}
 =\sum_{t\ge1}g_t\sum_{u=1}^t S^{u-1}RB^{t-u}.
\end{equation}
Taking powers of the block matrix verifies \eqref{eq:block}. The local terms are $b_j=z\xi{\cal G}(h_j,z)$ and $d_j=z\xi{\cal G}(h_j\alpha,zM_j)$. The backward recursion \eqref{eq:back} then yields the age transform. The next construction evaluates the same occupation identity when service supplies the finite representation.

\subsubsection{A rational service law}\label{sec:dual}
Let $(\beta,V,v)$ be a finite service representation, with $v=(I-V)\one$ and $g_t=\beta V^{t-1}v$. Observe the queue just after each offer, when the next gap is fresh. To reach the next offer, drain the existing work through a matrix $D$ whose nonzero blocks are
\[
 D_{n,n}=V\quad(1\le n\le C),\qquad D_{n,n-1}=v\beta\quad(2\le n\le C).
\]
\rev{Blocks are indexed by the post-offer resident count $n=1,\ldots,C$. Within each block, the coordinates describe the remaining head service, including the next slot. The matrix $D$ advances that service by one slot.} A completion removes the head and, if another resident remains, starts its fresh service with row $\beta$. Absorption means the list has cleared. Obtain the stationary post-offer row $\rho$ by advancing through $F(D)$, moving each surviving block $j$ to $\min(j+1,C)$ and sending the missing mass to block one with row $\beta$. Start in block one with $\beta$ and use the Ces\`aro limit.

Write $b_n^{\rm a}$ for the row of admissions per offer ending at level $n$. Rejection requires a full predecessor and no completion, so
\[
 b_n^{\rm a}=\rho_n\ (n<C),\qquad b_C^{\rm a}=\rho_C(I-F(V)).
\]
\rev{During the next gap there are no further offers. If the existing work clears, its newest resident becomes the last delivered update and determines the monitor age until the next offer. This is the timestamp needed for the idle contribution. Let $A_C^*$ denote this resident's age just after a typical offer, and let $\eta_n(z)$ be the row at level $n$ weighted by $z^{A_C^*}$. At the next offer, an admission sets this age to zero. A rejection means that no completion occurred during the gap $X$, so the newest resident has aged by $X$ and the head has continued service for those $X$ slots. Therefore}
\begin{equation}\label{eq:retained}
 \eta_n=b_n^{\rm a}\ (n<C),\qquad
 \eta_C=b_C^{\rm a}+\eta_C F(zV)=b_C^{\rm a}(I-F(zV))^{-1}.
\end{equation}
Only the full level needs a timestamp carried from the previous offer. Throughput is $\lambda_C=\sum_n b_n^{\rm a}\one/\mu_X$.

To convert the offer balance into an age law, let $W$ be the total work just after the offer, including all unstarted services. Define the columns
\[
 u=z(I-zD)^{-1}(I-D)\one,\qquad
 i=U_X(z)\one-U_X(zD)\one .
\]
Here $U_X(zD)=\sum_{k\ge0}\barF_X(k)(zD)^k$. \rev{Write $u_n$ and $i_n$ for the blocks corresponding to $n$ residents.} The column $u$ gives the transform of $W$ by absorption. The column $i$ gives the expected sum of $z^k$ over $W\le k<X$, because $D^k\one$ gives the chance of unfinished work at offset $k$. Then
\begin{equation}\label{eq:service}
 \mu_X H_C(z)=U_T(z)\sum_n b_n^{\rm a}u_n(z)+G(z)\sum_n\eta_n(z)i_n(z).
\end{equation}
To verify this identity, use $I=(L-B)^+$ in \eqref{eq:first}. This gives
\[
 H_C(z)=\lambda_C U_T(z)\ep z^B+\lambda_C G(z)\ep\sum_{k=B}^{L-1}z^k ,
\]
where empty sums vanish. On admission $W=B$. In a raw gap with $W<X$, the idle contribution uses exactly the powers from $A_C^*+W$ through $A_C^*+X-1$. Summing per offer proves \eqref{eq:service}. For the physical countdown, the inverse in \eqref{eq:retained} is well defined for $z<1$, since its geometric series is bounded by $\sum_{j\ge0}F(z)^j$. Appendix~\ref{app:linear} transfers the calculation to signed coordinates.

\subsection{Probabilities through a prescribed age}\label{sec:horizon}
The violation probability at threshold $h$ requires the first $h$ age probabilities. The stationary balance depends on durations of every length through one matrix average. \rev{Once that average and the mean of the other input are available, only a finite prefix of its probabilities is needed for these coefficients.}

\begin{prop}[Data for one horizon]\label{prop:horizon}
Fix $h\ge1$. Given the indicated rational clock, the following data determine $\lambda_C$ and $p_{\Delta,C}(1),\ldots,p_{\Delta,C}(h)$.
\begin{center}
\small\normalfont
\begin{tabular}{@{}llll@{}}
\toprule
Rational clock & Mean & Matrix average & Additional masses\\
\midrule
Arrival gap $X$ & $\mu_T$ & $G(S)$ & $g_1,\ldots,g_{h+\ell_0-1}$\\
Service $T$ & $\mu_X$ & $F(D)$ & $p_1,\ldots,p_{h-1}$\\
\bottomrule
\end{tabular}
\end{center}
Here $\ell_0$ is the largest Jordan block size at zero of $S$ in \eqref{eq:decision}. The initiating state gives $\ell_0\ge1$. If $Q$ and $Q+q\alpha$ are nonsingular then $\ell_0=1$.
\end{prop}

\rev{The extra $\ell_0-1$ service masses account for a possible pole at zero in the matrix resolvent used below. Although that pole cancels in the final row series, its order determines how many coefficients of $G(z)$ are needed to recover the first $h$ age probabilities.}

\begin{proof}
For rational gaps, solve \eqref{eq:balance} once. Collect all service positions in a single row series
\begin{align}
 W(z)&=\sum_{t\ge1}g_t\sum_{u=1}^t z^{t-u+1}\xi S^{u-1}\nonumber\\
     &=z\xi\{G(S)-G(z)I\}(S-zI)^{-1}.\label{eq:row}
\end{align}
Multiplication by $S-zI$ telescopes the inner sum. The series defines the expression at removable singularities. For $W_k=[z^k]W(z)$ and $k\ge1$, the inputs of \eqref{eq:back} are
\begin{equation}\label{eq:localcoeff}
 [z^k]b_j=W_k h_j,\qquad [z^k]d_j=(W_k h_j)\alpha M_j^{k-1}.
\end{equation}
The resolvent in \eqref{eq:row} has a pole of order $\ell_0$ at zero. Its Laurent product through degree $h$ therefore uses $G$ only through degree $h+\ell_0-1$ once $G(S)$ is known. Removing $\star$ leaves an invertible block if $Q$ and $Q+q\alpha$ are nonsingular. Truncate the subsequent products in \eqref{eq:back} and \eqref{eq:monitor} at degree $h$.

For rational service, $F(D)$ includes $F(V)$ on its diagonal and determines all admission rows. Put $E_k=[z^k]\eta_C(z)$. Equation~\eqref{eq:retained} gives
\[
 E_0=b_C^{\rm a},\qquad E_k=\sum_{x=1}^k p_x E_{k-x}V^x\quad(k\ge1),\quad
 [z^k]i(z)=\barF_X(k)(\one-D^k\one).
\]
The second sum in \eqref{eq:service} is multiplied by $G(z)$, whose constant term is zero. Degree $h-1$ thus suffices for both rows and columns in that sum. The first sum uses the service clock and the admission rows alone.
\end{proof}

\begin{rem}[A finite input prefix can miss a low age]\label{rem:prefix}
\rev{The matrix average in Proposition~\ref{prop:horizon} cannot generally be replaced by the companion mean and a finite input prefix. This already occurs for the probability of age one. Take $C=1$ and $X=2$.} The next admission gap is $2\lceil T/2\rceil$, so $p_{\Delta,1}(1)=\PP(T=1)/(2\E\lceil T/2\rceil)$. For any fixed prefix length choose an even $n$ beyond it. Give half the service mass to one. Place the other half at $n+1$ in the first law, and split it equally between $n$ and $n+2$ in the second. The prefix and mean agree but the two values of $p_{\Delta,1}(1)$ differ. This is why Proposition~\ref{prop:horizon} retains an average over the entire service law.
\end{rem}

\rev{A matrix average includes the effect of long durations on stationary admission and occupancy probabilities. With bounded service, this average itself needs only a finite input prefix. If $T\le M$ almost surely, the physical service countdown gives $D^{CM}=0$ since even a full queue drains in $CM$ slots. The service row of Proposition~\ref{prop:horizon} then requires only $\mu_X$ and the gap probabilities through $\max(CM-1,h-1)$. This provides a finite calculation that can also be used after truncating an unbounded service law.}

\subsection{Certified evaluation for nonrational inputs}\label{sec:approx}
\rev{When neither PGF is rational, the residual-clock construction is countable. We obtain a finite approximation by replacing $T$ with $\widetilde T=T\wedge M$ while retaining the original gap law. Denote the resulting age by $\widetilde\Delta_C$. The bounded-service calculation above evaluates its probabilities through any finite threshold.}

\rev{To control the error, we use a positive-probability sequence of short services and long gaps that makes an offer find the queue empty. At that admission, both the head service and the next arrival gap are fresh, so the admission-chain state no longer depends on its earlier state. Such a sequence exists whenever the gap law has unbounded support, as every nonrational gap law does. The next proposition gives sufficient conditions for this reset and bounds the stationary probability error caused by capping service.}

\begin{prop}[Certified truncation]\label{thm:tv}
Choose integers $x>t\ge1$ with $p_{\rm s}=\PP(T\le t)>0$ and $q_{\rm g}=\PP(X\ge x)>0$. Set
\begin{equation}\label{eq:reset}
 b=\max\{1,\lceil(C-1)t/(x-t)\rceil\},\qquad
 H_0=(C+b)/(p_{\rm s}^{C+b-1}q_{\rm g}^b).
\end{equation}
\rev{The constant $H_0$ bounds the mean number of admission transitions to a reset, uniformly in the initial state. Let $u_v$ be the probability of an offer $v$ slots after an offer, with $u_0=1$. If $\widetilde\lambda_C$ is the admission rate under capped service, then $\widetilde\kappa_C=1/(\mu_X\widetilde\lambda_C)$ is the mean number of offers per admission. Put}
\begin{align*}
 \epsilon&=\barF_T(M),\qquad \delta_*=\min(1,H_0\epsilon),\\
 D_M&=\sum_{v=0}^{M-1}u_v\min\{\delta_*,\barF_T(v)\}+f_T(M),\qquad
 W_M=\min(1,D_M/\widetilde\kappa_C).
\end{align*}
Let $d_{\rm TV}$ denote the supremum of the difference in probabilities over all age events. Then
\begin{equation}\label{eq:tv}
 \dtv(\Delta_C,\widetilde\Delta_C)
 \le \delta_{C,M}:=1-(1-W_M)(1-\epsilon)^C\ \longrightarrow\ 0
\end{equation}
as $M\to\infty$ at each fixed $C$.
\end{prop}
\rev{The renewal probabilities are computed successively from $u_v=\sum_{x=1}^v p_xu_{v-x}$ for $v\ge1$. Thus all terms in the bound require only finite prefixes and the two means. Appendix~\ref{app:tv} proves the estimate using the admission-chain construction in Appendix~\ref{app:admit}. The bound can be conservative when empty-system resets are rare.}

\subsection{Mean age and its approximation}
A bound on event probabilities controls any fixed threshold. Controlling the mean also requires a bound on the unobserved tail. The same argument establishes exactly when the mean is finite.

\Needspace{10\baselineskip}
\begin{prop}[Mean age and tail control]\label{prop:mean}
For every finite capacity $C$,
\[
 \bar\Delta_C<\infty\quad\Longleftrightarrow\quad
 \E X^2<\infty\ \text{and}\ \E T^2<\infty .
\]
If both second moments are finite, then for each integer $k\ge1$ and $H=(C+2)k$,
\begin{equation}\label{eq:remainder}
 \E(\Delta_C-H)^+\le R_C(k):=\frac{C+2}{\mu_X}
 \left\{(C+1)\E[((T-k)^+)^2]+\E[((X-k)^+)^2]\right\}.
\end{equation}
Under the reset condition of Proposition~\ref{thm:tv},
\begin{equation}\label{eq:meanerr}
 \left|\bar\Delta_C-\sum_{j=0}^{H-1}\PP(\widetilde\Delta_C>j)\right|
 \le H\delta_{C,M}+R_C(k).
\end{equation}
\end{prop}

Appendix~\ref{app:tv} proves the criterion and both bounds. The remainder \eqref{eq:remainder} is valid without a reset condition. For a prescribed mean error, first choose $k$ to control that remainder, and then choose $M$ to control the first $H$ probabilities. This requires the second moments or certified bounds on their tails.

\subsection{Procedure for a fixed capacity}
For a deadline, use Proposition~\ref{prop:horizon} with whichever input has a finite representation. With rational gaps, form $G(S)$, solve \eqref{eq:balance} and obtain the local coefficients from \eqref{eq:row}--\eqref{eq:localcoeff}. Run \eqref{eq:back} once from $C-1$ down to zero. With rational service, form $F(D)$ and compute the coefficients at offers from \eqref{eq:retained}--\eqref{eq:service}. In either case sum the resulting probabilities as in \eqref{eq:cost}. \rev{For the mean, first check the second-moment condition in Proposition~\ref{prop:mean}, then differentiate the transforms at one as justified in Appendix~\ref{app:linear}.}

If neither PGF is rational, cap service and use the bounded-service calculation. Increase the cap until \eqref{eq:tv} or \eqref{eq:meanerr} gives the desired accuracy. This procedure evaluates a specified capacity. Choosing among all positive integer capacities requires one further comparison.

\section{Optimal Capacity for a Fixed Objective}\label{sec:choice}
The previous sections evaluate age at a specified capacity. Minimizing over every positive integer capacity requires an additional argument, because an unevaluated larger queue might have a lower cost. This section constructs one lower bound for all such queues and proves that it eventually exceeds a cost already attained.

Fix the input laws. Let $c_C$ be either $V_C(h)$ for a fixed threshold $h$, or $\bar\Delta_C$ when both second moments are finite. Write $V_*(h)=\inf_{C\ge1}V_C(h)$ and let $C_h$ be the least minimizer when this infimum is attained. Define $C_{\rm mean}$ analogously for mean age. Theorem~\ref{thm:opt} proves attainment and gives a finite search.

\subsection{A lower bound for all larger capacities}
A forward view of age exposes the unfinished work that a fresh update must wait for. Starting at a boundary $s$, let $J(s)$ be the delay until delivery of the first admitted update generated at or after $s$. For every integer $h\ge0$,
\begin{equation}\label{eq:fresh}
 J(s)>h\quad\Longleftrightarrow\quad\Delta_C(s+h)>h .
\end{equation}
Both events mean that no update generated since $s$ has reached the monitor by $s+h$. Stationarity therefore makes the distribution of $J$ equal to the age distribution. We can bound age by bounding this forward delay.

Let $O_i$ be the time of offer $i$, $X_i=O_{i+1}-O_i$, and attach a fresh service mark $T_i^{\rm a}$ to every offer, even a discarded one. Write $W_{C,i}$ for the total work after the decision at $O_i$. For $O_i<s\le O_{i+1}$ the first candidate for a fresh delivery is offer $i+1$. If admitted, its delay from $s$ is
\begin{equation}\label{eq:ideal}
 J_C^0(s)=O_{i+1}-s+(W_{C,i}-X_i)^++T'.
\end{equation}
If it is refused, the first successful offer can start service only after the old work clears. It may arrive even later. Hence $J_C^0(s)\le J(s)$ under a coupling using the same fresh $T'$ for the first successful offer. Its service is independent of the work and the time at which it enters.

Let $t_0=\min\{t:g_t>0\}$ be the minimum service time. For any $K\ge1$, a queue with $C\ge K$ can refuse an offer only when it holds at least $m_K=1+(K-1)t_0$ slots of work. The head has at least one slot left and every waiting packet needs at least $t_0$. This suggests a common comparison process whose retained work is capped in slots. For a cap $m\ge1$, define
\begin{equation}\label{eq:dam}
 Z_{m,i+1}=\min\{m,(Z_{m,i}-X_i)^++T_{i+1}^{\rm a}\}.
\end{equation}
This process accepts the service mark of every offer and then caps the total work at $m$. Start it empty and let $Z_m$ have the selected stationary post-offer law. Its state space is $\{1,\ldots,m\}$.

\begin{lem}[A common lower bound]\label{lem:cap}
For $C\ge K$, $\Delta_C$ stochastically dominates a variable $\mathcal D_{m_K}$ with law
\begin{equation}\label{eq:loss}
 \E g(\mathcal D_m)=\frac1{\mu_X}\E\sum_{a=0}^{X-1}
   g\!\left(a+(Z_m-X)^++T'\right)
\end{equation}
for every nonnegative $g$. In this expression $Z_m,X,T'$ are independent. The law of $\mathcal D_m$ is stochastically nondecreasing in $m$.
\end{lem}
\begin{proof}
Couple \eqref{eq:dam} and the queue from empty with the same gaps and offered marks. Assume $Z_{m_K,i}\le W_{C,i}$. If the next offer enters, both workloads add the same mark after draining, and the cap preserves the inequality. If it is refused, the actual work already exceeds or equals $m_K$. Induction gives the order after every decision. Apply it to \eqref{eq:ideal} and average over the $X_i$ observation boundaries, whose offsets $O_{i+1}-s$ run from $X_i-1$ to zero. Passing to stationary averages for bounded increasing $g$ proves domination. Truncation covers unbounded $g$. The update in \eqref{eq:dam} is nondecreasing in its cap and current work.
\end{proof}

\subsection{A stopping rule and its guarantee}
The comparison law in \eqref{eq:loss} gives explicit lower bounds for the two objectives,
\begin{align}
 L_m^{(h)}&=1-\frac{\E\min\{X,(h+1-T'-(Z_m-X)^+)^+\}}{\mu_X},\label{eq:lbv}\\
 L_m^{(\rm mean)}&=\mu_T+\frac{\E[X(X-1)]}{2\mu_X}
             +\frac{\E[X(Z_m-X)^+]}{\mu_X}.\label{eq:lbm}
\end{align}
The first formula counts successful offsets in a renewal gap, and the second averages their delays. For the selected objective, let $l_K$ be the corresponding expression at $m=m_K$. Lemma~\ref{lem:cap} gives $c_C\ge l_K$ for every $C\ge K$, and $l_K$ increases with $K$. The balance in \eqref{eq:dam} requires only the probabilities of the two durations below $m$ and their remaining masses. Equation~\eqref{eq:lbv} also needs masses through $h$ and $\mu_X$. In \eqref{eq:lbm} the last expectation uses only gaps below $m$, and the first two terms use the indicated moments.

\begin{thm}[Finite search for an optimal capacity]\label{thm:opt}
Under the model of Section~\ref{sec:model}, a minimizing capacity exists for every fixed integer threshold $h\ge0$. A minimizing capacity also exists for mean age when $\E X^2,\E T^2<\infty$. If $\PP(T>X)=0$, all capacities have the same age law. For the threshold objective with $h<t_0$, every cost equals one. In every other case there is a finite $K\ge2$ such that
\begin{equation}\label{eq:stopall}
 \boxed{\quad l_K>\min_{1\le C<K} c_C .\quad}
\end{equation}
For any $K$ satisfying this inequality,
\[
 \arg\min_{C\ge1}c_C=\arg\min_{1\le C<K}c_C .
\]
No stability assumption on the infinite-capacity queue is required.
\end{thm}

\rev{The exceptional cases have direct interpretations. If $\PP(T>X)=0$, each service finishes by the next offer, so no queue forms and capacity has no effect. If $h<t_0$, every observed age exceeds the threshold. Both cases can be settled before searching.}

In every other case, evaluate $c_1$ and start with $K=2$. Compute $l_K$ and compare it with the best cost at capacities below $K$. If \eqref{eq:stopall} holds, every omitted capacity is strictly worse and the search stops. Otherwise evaluate $c_K$, update the best cost and increase $K$. The test retains all ties and requires no monotonicity of the actual costs.

The lower bound alone justifies stopping whenever \eqref{eq:stopall} holds. To prove that it will hold, Appendix~\ref{app:opt} shows that the bound increases to the cost of accepting every offer, allowing infinite workload, and that some finite queue has strictly smaller cost. For a fixed deadline, a sufficiently full queue already contains too much work to meet it. In that situation rejecting the next offer cannot turn a success into a failure. Deleting its work can nevertheless make a later success possible. For the mean, the cost of missing a fresh offer is bounded by an integrated tail of the gap distribution. This cost eventually becomes smaller than the mean delay caused by retaining the additional work. These strict comparisons are what guarantee a finite search.

\begin{rem}[Accuracy of the decision]\label{rem:accuracy}
Suppose the calculation for each tested $C$ gives an interval $[a_C,b_C]$ containing its cost. Replace the right side of \eqref{eq:stopall} by $\min_{C<K} b_C$ and use a certified lower estimate of $l_K$. On success the omitted capacities are all strictly worse. If all intervals can be refined arbitrarily, at stage $K$ use widths at most $1/K$ for every tested cost and the bound. A fixed strict gap in \eqref{eq:stopall} persists at all larger $K$ by monotonicity of $l_K$. Thus this procedure also stops. A tested capacity whose upper bound is below every other lower bound is uniquely optimal. Otherwise, choosing a capacity with the smallest upper bound incurs excess cost at most $\min_{C<K} b_C-\min_{C<K} a_C$. Refining the intervals on the finite list gives any requested additive accuracy. Exact ties may require analytic comparisons. The theorem bounds the number of capacities, independently of the effort needed to resolve the costs within that list.
\end{rem}

\section{Capacity as the Age Threshold Increases}\label{sec:scaling}
\rev{Theorem~\ref{thm:opt} answers the optimization question at each fixed threshold. We now ask how the answer changes as the threshold grows. We first obtain an explicit growth law for geometric inputs below saturation. We then compare the effects of long services and long arrival gaps. A condition on their integrated tails makes one place eventually optimal. Under the arrival-tail assumptions below, a uniform second-order expansion identifies the remaining capacity dependence and, when blocking is possible, forces exact minimizing capacities to diverge. Recall that $C_h$ is the least minimizing capacity and $V_*(h)$ is the minimum violation probability.}

\subsection{Geometric inputs and a growth law}
Geometric inputs reduce the age law to a positive mixture, which makes the effect of adding one place explicit. Let $X$ and $T$ be geometric on the positive integers, with respective success probabilities $p$ and $\gamma$ in $(0,1)$. Write
\[
 a=1-\gamma,\quad b=1-p,\quad r=\frac{pa}{b\gamma},\qquad
 w_n=\frac p\gamma r^{n-1},\quad Z_C=b+\sum_{n=1}^C w_n .
\]
\rev{Using independent fresh variables in each expression, define the auxiliary durations}
\[
 D_*=T_1+T_2+X-1,\qquad D_n=\sum_{j=1}^{n+1}T_j-1\quad(n\ge1).
\]
\begin{prop}[Adding one place]\label{prop:geom}
The stationary age law is the mixture
\begin{equation}\label{eq:mix}
 Z_C\law(\Delta_C)=b\law(D_*)+\sum_{n=1}^C w_n\law(D_n).
\end{equation}
For $h\ge1$ the least minimizing capacity $C_h$ is the first $C\ge1$ such that
\begin{equation}\label{eq:stop}
 \PP(D_{C+1}>h)\ge V_C(h).
\end{equation}
In particular, $C_h=1$ if $p\ge\gamma$.
\end{prop}

\rev{Here $\law(Z)$ denotes the distribution of $Z$; the mixture probabilities are $b/Z_C$ and $w_n/Z_C$. The mixture makes the capacity comparison local.} Adding a place averages the old violation probability with that of the additional service sum. These component costs increase with their index. Once an addition fails to improve the current cost, every later addition also fails. Appendix~\ref{app:geom} derives the mixture and its stopping rule from the position recursion.

\rev{Below saturation, meaning $p<\gamma$ or equivalently $\mu_T<\mu_X$, this local rule determines the rate at which the optimal capacity grows. The identity $\PP(D_n>h)=\PP(\Bin(h+1,\gamma)\le n)$ relates each service-sum tail to a binomial lower tail. Its exponential decay rate appears in the next theorem.}
\Needspace{8\baselineskip}
\begin{thm}[Growth of the optimal capacity]\label{thm:geo}
Suppose $0<p<\gamma<1$. Set $N=h+1$, $\eta=1-p/\gamma$ and
\[
 I(x)=x\log(x/\gamma)+(1-x)\log((1-x)/a).
\]
All logarithms are natural. Let $c$ be the unique point of $(0,\gamma)$ with $I(c)=-\log b$, and put $\ell_*=\log(\gamma(1-c)/(ac))$. Then, as $h\to\infty$,
\begin{equation}\label{eq:growth}
 C_h=cN+\frac{\log N}{2\ell_*}+O(1),\qquad V_*(h)\sim b^N/\eta .
\end{equation}
\end{thm}

The first component in \eqref{eq:mix} contains an arrival gap. Each further component contains an additional service. At the optimal capacity a binomial lower tail from the latter terms balances the probability of a long arrival gap. Its exponential rate determines $c$ and its prefactor gives the logarithmic correction. Appendix~\ref{app:geom} proves this balance.

\subsection{Eventual optimality of one place}\label{sec:heavy}
A single exceptionally long service or arrival gap can dominate the violation probability. To describe this regime, recall the integrated tails $f_Z(h)=\E(Z-h)^+$, set the offer rate $\lambda_a=1/\mu_X$, and put $m=\mu_X+\mu_T$. Define
\[
 b_h=\frac{f_X(h)+f_T(h)}m .
\]
\rev{Since $b_0=1$ and $b_h\downarrow0$, this normalization defines the survival sequence of a positive integer reference variable. Assume it is long-tailed and subexponential. Thus $b_{h+1}/b_h\to1$, and the tail of a sum of any fixed $k$ independent reference variables is asymptotic to $k b_h$. In this regime one large term determines the leading tail. A positive sequence $v(h)$ is regularly varying of index $-\alpha$ if $v(\lfloor th\rfloor)/v(h)\to t^{-\alpha}$ for every $t>0$. Regularly varying $b_h$ of negative index satisfy the assumption, as verified in Appendix~\ref{app:heavy}.}

\begin{thm}[Service and gap contributions]\label{thm:heavy}
Under the preceding assumption,
\begin{equation}\label{eq:heavy}
 V_*(h)\sim V_1(h)\sim\lambda_a f_X(h)+\lambda_1 f_T(h).
\end{equation}
If $f_X(h)=O(f_T(h))$, capacity one is the unique minimizer for every sufficiently large integer $h$.
\end{thm}

\rev{The equivalence in \eqref{eq:heavy} identifies the leading violation term. The additional condition $f_X(h)=O(f_T(h))$ yields eventual unique optimality. The next subsection shows why the leading term alone need not identify the exact minimizing capacity.}

Appendix~\ref{app:heavy} derives the upper estimate by evaluating the age law at one place. The lower estimate holds simultaneously at every capacity. A long arrival gap precludes any fresh update. A long service prevents the delivery of one. The time spent in the latter event is proportional to throughput, which increases weakly with capacity. This explains why accepting more packets can be costly at a long deadline.

\subsection{Arrival tails and divergence of the optimizer}\label{sec:gap}
When long arrival gaps dominate, the leading term in \eqref{eq:heavy} can be the same at every fixed capacity. The next term then carries the capacity dependence. It involves $A_C^*$, the age of the newest resident just after an offer, introduced in Section~\ref{sec:dual}. This age is zero on admission and positive on refusal. Its expectation is taken per offer. For rational service it is obtained from \eqref{eq:retained}, and the admission formula \eqref{eq:refusal} in Appendix~\ref{app:heavy} covers the general case.

\begin{thm}[Cost of a rejected offer]\label{thm:gap}
Suppose $\mu_T<\mu_X$, $\barF_X$ is regularly varying of index $-\alpha$ for $\alpha>1$, and $f_T(h)=o(\barF_X(h))$. Then
\begin{equation}\label{eq:gap}
 V_C(h)=\frac{f_X(h)+(\mu_T-1+\ea A_C^*)\barF_X(h)}{\mu_X}
                  +o(\barF_X(h))
\end{equation}
uniformly over all finite $C$. More precisely, the remainder divided by $\barF_X(h)$ tends to zero uniformly in $C$. In particular,
\begin{equation}\label{eq:gapinf}
 V_*(h)=\frac{f_X(h)+(\mu_T-1)\barF_X(h)}{\mu_X}+o(\barF_X(h)).
\end{equation}
If $\PP(T>X)>0$, then for every integer-valued capacity choice $C(h)\ge1$,
\begin{equation}\label{eq:iff}
 V_{C(h)}(h)-V_*(h)=o(\barF_X(h))
 \quad\Longleftrightarrow\quad C(h)\longrightarrow\infty .
\end{equation}
\end{thm}

Appendix~\ref{app:gap} uses one stable infinite queue to control unfinished work uniformly over all finite capacities. The coefficient $\ea A_C^*$ is the remaining cost of refused offers. Since $f_X(h)\sim h\barF_X(h)/(\alpha-1)$, every fixed capacity attains the optimal leading term. Only the next term detects the cost of keeping a fixed buffer. The finite search in Theorem~\ref{thm:opt} guarantees attainment for every $h$. When $\PP(T>X)>0$, every sequence of exact minimizers therefore diverges in this regime. Equation~\eqref{eq:iff} gives no growth rate.

\section{Examples and Numerical Results}\label{sec:examples}
\rev{We first illustrate what the two packet-order recursions record on one trajectory. The numerical studies then evaluate three consequences of the characterization: exact capacity selection for rational inputs, certified approximation for nonrational inputs, and different capacity choices for input laws with the same first two moments.}

\Needspace{11\baselineskip}
\begin{rem}[Following a single packet]\label{rem:path}
Consider an update generated at time zero and admitted behind two packets in a three-place queue. The head has three slots of service remaining, and the second and tagged packets require two and four slots, respectively. \rev{The only further offers before time $9$ occur at $1$, $2$, $5$ and $7$.} At the departures at $3$, $5$ and $9$ its successive positions are $2,1,0$. The first observation contributes $z^3$ to the local age calculation. The next two services multiply it by $z^2$ and $z^4$, giving a delivery delay of nine slots. The rejected offers at $1$ and $2$ leave the packet last. It is still last when the departure at $5$ is recorded. The admission at that same boundary then places a packet behind it. The tagged packet contributes to the delivery term at $9$ and contributes nothing to the idle term.
\end{rem}

\subsection{\rev{Exact evaluation and global capacity selection}}\label{sec:exactexample}
\rev{This example combines finite evaluation of the age law with the workload bound that certifies a global optimum. We choose rational input laws whose residual representations require signed coordinates, illustrating the construction in Section~\ref{sec:representation}.} For $0<a,b<1$ and $-1<c<1$ let $\theta=\arccos c$ and assign mass proportional to $a^k(1+b\cos(k\theta))$ to $k+1$, $k\ge0$. Its PGF is $zR(z)/R(1)$, where
\[
 R(z)=\frac1{1-az}+b\frac{1-caz}{1-2caz+a^2z^2}.
\]
Take $(a,c,b)=(1/2,3/5,1/2)$ for $X$ and $(1/3,5/13,1/3)$ for $T$. \rev{Both PGFs are rational of order three. Neither duration is the absorption time of a finite Markov chain, as verified in Appendix~\ref{app:nonphase}, so the signed-coordinate representation is needed here.}

For the gaps, Lemma~\ref{lem:rank} gives the continuation matrix
\[
 Q=\begin{pmatrix}0&9/22&0\\0&0&101/270\\165/202&-297/202&11/10\end{pmatrix}.
\]
At capacity two, a six-coordinate balance gives the local terms. The two-position recursion reduces to
\[
 a_0=b_0+G(z)b_1,\qquad e_0=d_0+d_1G(zQ).
\]
The first term in each expression is contributed by the packet initiating service after an empty departure. The second follows the waiting packet through one more service. At $z=1/2$ the local terms are $b_0=0.27044034$ and $b_1=0.14948830$. With $G(1/2)=4070/9683$ the two contributions are
\[
 a_0=0.33327390,\qquad e_0\ell=0.13798827 .
\]
Substitution in \eqref{eq:monitor} gives $H_2(1/2)=0.23667514$. All decimals here are rounded after the calculation. To compare capacities we computed the coefficients through age eight and differentiated at one. Table~\ref{tab:exact} gives the resulting costs.

\begin{table}[!ht]
\centering
\caption{\rev{Exact age costs for the rational input laws. The last row bounds every capacity $C\ge7$.}}\label{tab:exact}
\begin{tabular}{@{}crrr@{}}
\toprule
Capacity $C$ & Throughput $\lambda_C$ & Mean $\bar\Delta_C$ & Violation $V_C(8)$\\
\midrule
1 & 0.47002581 & \textbf{2.48626228} & 0.00929440\\
2 & 0.53259462 & 2.70622237 & \textbf{0.00885939}\\
3 & 0.55477423 & 2.96206068 & 0.01144039\\
4 & 0.56538079 & 3.17314091 & 0.01705450\\
5 & 0.57099535 & 3.33349204 & 0.02552528\\
6 & 0.57408410 & 3.44988519 & 0.03548331\\
\midrule
$\ge7$ & & $\ge3.22391345$ & $\ge0.01022613$\\
\bottomrule
\end{tabular}
\end{table}

Since $t_0=1$, the workload cap in \eqref{eq:dam} is $m_K=K$. At $K=3$ the mean lower bound is $2.57863944$, already above the cost at one place. For the deadline the bound at $K=6$ is approximately $0.00821818$, too small to stop. At $K=7$ it exceeds the best tested violation probability. One place uniquely minimizes mean age, whereas two places uniquely minimize the eight-slot violation probability over all finite capacities. These are global optima certified by the exclusion test. All comparisons use rational arithmetic before display rounding. The lower bounds in the last table row are rounded down. An independent forward calculation of the first fresh delivery agrees exactly with the backward recursion on every displayed cost and on all age probabilities through eight.

\subsection{Certified evaluation for two nonrational inputs}
This example tests whether service truncation gives a useful error bound when both residual representations are infinite.
Let $\PP(J=j)=(15/16)16^{-j}$ for $j\ge0$. Use independent copies of $J$ for each draw. Take $X=1$ with probability $1/4$ and $X=3\cdot2^J$ otherwise. Take $T=1$ with probability $1/2$ and $T=4\cdot2^J$ otherwise. Their means are $149/56$ and $37/14$. Neither law has a positive exponential moment. A rational PGF has no pole on the closed unit disk because its defining series converges absolutely there. It therefore has radius greater than one, ruling out rationality for either input here.

For $C=2$, choose $t=1,x=2$ in \eqref{eq:reset}, giving $H_0=16$. Table~\ref{tab:caps} uses the exact gap mean and caps service only. For the service cap $M$, the calculation needs gap masses only through $2M-1$ at the displayed threshold. The last column uses \eqref{eq:tv} and outward rounding.

\begin{table}[!ht]
\centering
\caption{Effect of the service cap on the eight-slot violation probability at capacity two.}\label{tab:caps}
\begin{tabular}{@{}crrc@{}}
\toprule
$M$ & $\PP(\widetilde\Delta_2>8)$ & Error bound & Interval for $V_2(8)$\\
\midrule
  8 & 0.12714410 & 0.109503208 & $[0.01764088,\,0.23664731]$\\
 16 & 0.13210569 & 0.012477362 & $[0.11962832,\,0.14458305]$\\
 32 & 0.13263251 & 0.001503286 & $[0.13112921,\,0.13413580]$\\
 64 & 0.13269831 & 0.000184221 & $[0.13251409,\,0.13288254]$\\
128 & 0.13270654 & 0.000022800 & $[0.13268373,\,0.13272934]$\\
\bottomrule
\end{tabular}
\end{table}

The interval contracts as the service cap increases. At $M=128$ its width is less than $4.6\cdot10^{-5}$. The point estimates need not approach the limit monotonically, so the guaranteed interval supplies the accuracy statement.

\subsection{The same service moments can give different optimal capacities}
The last example examines whether the first two service moments suffice for capacity selection. Take geometric gaps with $p=1/4$. Compare geometric service with $\gamma=1/2$ to a service law with
\begin{equation}\label{eq:numeric}
 \PP(T>k)=\frac8{(k+2)(k+3)(k+4)}+\frac23\one_{\{k<2\}},\qquad k\ge0 .
\end{equation}
Both laws have $\E T=2$ and $\E T^2=6$ by summation. The second service law has a polynomial tail, so only the gap PGF is rational. For this service law, $f_T(h)=4/((h+2)(h+3))$ for $h\ge2$. A simple sufficient test for one place follows from the residual service bound $V_C(h)\ge\lambda_C f_T(h)\ge\lambda_2 f_T(h)$ for $C\ge2$ proved in Appendix~\ref{app:heavy}.

\begin{figure}[!ht]
\centering
\includegraphics[width=.97\linewidth]{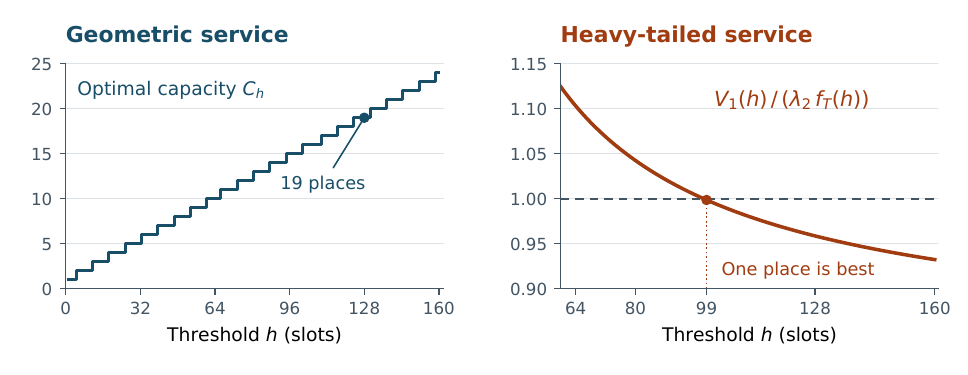}
\caption{\rev{Left, the least optimizing capacity under geometric service. Right, the ratio $V_1(h)/(\lambda_2 f_T(h))$ for the service law in \eqref{eq:numeric}. A ratio below one certifies that one place is uniquely optimal. The first threshold certified by this test is $99$; the optimizer may switch earlier.}}\label{fig:capacity}
\end{figure}

For \eqref{eq:numeric}, summing $G(3/4)$ through degree $128$ leaves a remainder bounded by $(3/4)^{129}\barF_T(128)$. The Bernoulli formula in Appendix~\ref{app:geom} gives $0.23985215126<\lambda_2<0.23985215128$. At $h=128$, coefficient extraction at one place gives $V_1(128)<5.402\cdot10^{-5}$, whereas $\lambda_2 f_T(128)>5.633\cdot10^{-5}$. The optimal capacity at $h=128$ is one under \eqref{eq:numeric} and nineteen under geometric service. The common first two service moments therefore do not determine the optimal capacity for an age threshold. Figure~\ref{fig:capacity} connects this finite-threshold comparison to the two behaviors established in Section~\ref{sec:scaling}.

\begin{rem}[Endpoint comparisons]
\rev{The infinite-buffer age law provides another capacity benchmark and has been analyzed for geometric inputs \cite{endpoint}. Comparing it with capacity one does not, however, bracket the costs at intermediate capacities. For geometric gaps with $p=1/4$ and geometric service with $\gamma=1/2$, the mean ages at $C=1,2,\infty$ are $27/5,91/17,11/2$, and the eight-slot violation probabilities are $0.173953,0.164058,0.175516$, respectively. Both objectives are lower at two places than at either endpoint. The finite values follow from \eqref{eq:mix}; Appendix~\ref{app:geom} justifies its infinite-capacity limit. A global capacity comparison therefore requires a bound on the omitted capacities, such as Theorem~\ref{thm:opt}, rather than these two endpoint values alone.}
\end{rem}

\section{Conclusion}
The stationary age distribution in the finite FCFS blocking queue can be reconstructed from packet positions at departures. Each surviving packet advances one position and accumulates one service duration. Retaining the residual arrival time jointly with age for last packets supplies the idle contribution that is missing from a delivery-delay marginal alone. This closes the age calculation under independent renewal input.

\rev{The same characterization supports several levels of computation. A rational generating function for either input gives a finite-dimensional calculation from specified data of the other law. When neither law is rational, capping service times yields explicit probability error bounds and, under finite second moments, a mean error bound. These results specify the input data for exact age probabilities and control the error when truncation is required.}

\rev{For capacity design, the age law supplies the objective at each candidate. For each fixed age threshold, and for mean age under finite second moments, a common workload lower bound reduces the comparison to a finite candidate set after the cases of equal costs are handled.} The optimal capacity depends on the objective and on the input tails. A finite optimizer exists at each fixed threshold, while its behavior across thresholds ranges from eventual capacity one to divergence. These results show how information beyond the input means and variances can determine the preferred capacity.

\appendices
\section{Stationary Sampling and the Admission Chain}\label{app:admit}
This appendix constructs the stationary packet law underlying both calculations in the main text. We first follow the queue from one admission to the next and express the age distribution as a reward over that interval. \rev{We then prove existence of the stationary law selected by starting empty at an offer, as specified in Section~\ref{sec:model}.} The proof uses resets when a sufficiently long gap can clear the queue, and handles the remaining periodic and saturated cases separately. The preliminary balances are read within a stationary class until existence is established. \rev{The admission-state description also supplies the coupling used in the approximation bounds of Appendix~\ref{app:tv}.}

\subsection{A forward interval}
By the equivalence in \eqref{eq:fresh}, sampling $J(s)$ at an ordinary boundary gives the stationary age law. On $A_i<s\le A_{i+1}$, $J(s)=D_{i+1}-s$ visits $L_i$ consecutive values in reverse order. The smallest is $B_{i+1}=(B_i-L_i)^++T'$ and the exclusive upper endpoint is $P_i=D_{i+1}-A_i=\max(B_i,L_i)+T'$. Consequently
\begin{equation}\label{eq:second}
 H_C(z)=\lambda_C G(z)\ep\!\left[z^{(B-L)^+}[L]_z\right].
\end{equation}

\subsection{Crossing to the next admission}
Within this appendix let $s=(n,r)$ for the post-admission count $1\le n\le C$ and the residual service $r\ge1$ of the head, including the coming slot. Defer the assignment of a service mark until a packet first becomes the head. Equivalently, assign marks at admission but leave all unstarted marks unobserved. Let $S_k=X_1+\cdots+X_k$ for fresh gaps, with $S_0=0$. The earliest offset at which the queue has space, the number of gaps to the next admission and the resulting admission gap are
\begin{equation}\label{eq:cross}
 d_s=\begin{cases}1,&n<C,\\r,&n=C,\end{cases}
 \qquad K=\min\{k\ge1:S_k\ge d_s\},\qquad L=S_K .
\end{equation}
If the system is full, every offer before $r$ is lost. An offer at $r$ enters because completion comes first.

Let $u_v$ be the probability of a renewal at offset $v$ after an offer. The laws needed in \eqref{eq:cross} are
\begin{align}
 u_0&=1,\qquad u_v=\sum_{x=1}^v p_x u_{v-x}\quad(v\ge1), \nonumber\\
 l_s(t)&=\PP(L=t\mid s)=\one_{\{t\ge d_s\}}\sum_{v=0}^{d_s-1}u_v p_{t-v},
 & k_s&=\E[K\mid s]=\sum_{v=0}^{d_s-1}u_v .\label{eq:lawL}
\end{align}
The last renewal before crossing is unique. Every renewal below $d_s$, including zero, starts a gap of mean $\mu_X$, so $\E[L\mid s]=\mu_X k_s$.

\subsection{Draining the queue in packet order}
For one slot without an admission let $D_{\rm a}$ be the transition that keeps the empty state $0$ fixed and applies
\begin{equation}\label{eq:drain}
 (n,r)\longmapsto
 \begin{cases}
 (n,r-1),&r>1,\\
 (n-1,T_{\rm new}),&r=1,\ n>1,\\
 0,&r=1,\ n=1 .
 \end{cases}
\end{equation}
Each $T_{\rm new}$ is a fresh service. Let $A$ append an admission, sending $0$ to the law $\nu=\law(1,T)$ and $(n,r)$ with $n<C$ to $(n+1,r)$. Define $A$ arbitrarily on full states, which cannot occur at the crossing after draining. With $\delta_s$ the row concentrated at $s$, set
\begin{equation}\label{eq:kernel}
 P(s,\cdot)=\sum_{t\ge d_s}l_s(t)\delta_s D_{\rm a}^t A,\qquad
 \sigma P=\sigma,\qquad \sigma\one=1,\qquad \kappa_C=\sum_s\sigma_s k_s .
\end{equation}
The state $0$ belongs only to the intervening drain. The law $\sigma$ at successive admissions is selected from the initial distribution $\nu$.

\begin{lem}[Admission recursion]\label{thm:admit}
Let $m_s(b)$ be the mass at $b$ of $r+T_1+\cdots+T_{n-1}$ with independent services. Then $1\le\kappa_C\le\mu_T$, $\lambda_C=1/(\mu_X\kappa_C)$ and
\begin{equation}\label{eq:admit}
 \boxed{\displaystyle H_C(z)=\frac{G(z)}{\mu_X\kappa_C}
 \sum_s\sigma_s\sum_{b,t\ge1}m_s(b)l_s(t)\,z^{(b-t)^+}[t]_z .}
\end{equation}
\end{lem}
\begin{proof}
The last packet admitted leaves after all $n$ residents have been served, even if later offers enter. Thus its delay has law $m_s$. The next admission depends on the existing work only through $d_s$. Given $s$, the fresh gaps in \eqref{eq:cross} are independent of the unstarted service marks in $m_s$. This gives the product in \eqref{eq:admit}. Conditional on $L=t$ the queue evolves by \eqref{eq:drain} for $t$ slots, followed by admission, proving \eqref{eq:kernel}. The delay and the next state can share service marks. Only the delay and the crossing time have been factored.

Write $T_i$ for the service of admitted packet $i$. In stationary packet order,
\begin{equation}\label{eq:bound}
 B_i\le\sum_{j=0}^{C-1}T_{i-j},\qquad
 1\le K_i\le d_{s_i}\le T_{i-C+1}.
\end{equation}
Indeed a full admission has packet $i-C+1$ at the head, and a nonfull admission has $d_s=1$. The marks in packet order are i.i.d. because acceptance does not depend on the arriving mark. Averaging gives the bounds on $\kappa_C$. The mean admission gap is $\mu_X\kappa_C$. Substitution into \eqref{eq:second} proves the formula.
\end{proof}

\subsection{Resets and stationary sampling}\label{app:exist}
We justify the sampling convention of Section~\ref{sec:model} for all input laws. Put $t_0=\min\{t:g_t>0\}$. First suppose $\PP(X>t_0)>0$, equivalently that the parameters in \eqref{eq:reset} exist. A transition to an admission finding no residents is a reset. The head then has a fresh service and the arrival process starts afresh. Split $P$ in \eqref{eq:kernel} as
\[
 P=P_0+\beta\nu ,
\]
where $P_0$ keeps transitions without a reset and $\beta=\one-P_0\one$ is the column of reset probabilities.

After $C$ new admissions no original packet remains. Otherwise it and all $C$ newer packets would be present. Require that the next $C+b-1$ admitted services be at most $t$ and that the first raw gap following each of new admissions $C,\ldots,C+b-1$ be at least $x$. This event has probability $p_{\rm s}^{C+b-1}q_{\rm g}^b$, uniformly in the starting state. Indeed independent gap sequences may be used at successive admissions, discarding unused portions after a crossing. At new admission $C$ the work is at most $Ct$. Each specified gap permits a completion, so its next offer enters. Unless a reset occurs, each step reduces the work by at least $x-t$. Before the last gap the work is at most $Ct-(b-1)(x-t)\le x$. Thus there is a reset within $C+b$ steps. Iterating this bound gives
\begin{equation}\label{eq:potential}
 U=\sum_{j\ge0}P_0^j,\qquad U\one\le H_0\one,\qquad
 \sigma=\frac{\nu U}{\nu U\one}.
\end{equation}
The row is invariant because $U\beta=\one$. Iterating the balance of any invariant probability against $P_0$ leaves a vanishing remainder, proving uniqueness.

There is finite mean physical time between resets. If a cycle includes $N$ admissions, from one reset up to but excluding the next, each full admission uses a different head in \eqref{eq:bound}, from within the cycle. Thus $\sum_{i=1}^N K_i\le N+\sum_{i=1}^N T_i$. Membership of packet $i$ in this cycle is decided before drawing its service. Inclusion of each raw gap is likewise decided before drawing that gap. Summing expectations gives mean cycle length at most $\mu_X(1+\mu_T)H_0$. Regenerative averaging applies to the queue and the marked packet sequence. A reward involving the next packet can extend into the next independent cycle. Successive such cycle rewards are then one-dependent, so averaging the even and odd subsequences separately suffices for bounded slot rewards. The age before the first delivery has no effect on a time average.

\rev{The reset condition is unavailable when $X\le t_0\le T$ almost surely, so we establish the empty-start law in this regime directly.} At capacity one each admission starts afresh, with finite mean interval by $K\le T$ and \eqref{eq:lawL}. If $\mu_X=\mu_T$, both inputs equal $t_0$ deterministically. Starting empty, the count after each offer is one and $H_C(z)=z^{t_0}[t_0]_z/t_0$ for every $C$.

Suppose now $C\ge2$ and $\mu_X<\mu_T$. At most one packet completes between consecutive offers, so post-offer counts never decrease. They reach $C$ almost surely. Otherwise all offers would be admitted forever, contradicting the service rate bound by the strong law. The server works continuously from the first offer, and in the full regime the first offer at or after each completion takes the freed place before the next completion.

\rev{Here the offer countdown has finitely many states because $X\le t_0$. Its periodic alignments must be retained to identify the class selected from empty.} Let $g$ be the gcd of the union of the gap and service supports. At a completion the offset $U_0$ to the next offer, allowing zero, has the packet law
\begin{equation}\label{eq:offset}
 \pp(U_0=u)=\frac{g\barF_X(u)}{\mu_X}\one_{\{u\equiv0\pmod g\}},
 \qquad u\ge0 .
\end{equation}
Indeed, the raw offer countdown on offsets $0,\ldots,\max X-1$ has stationary mass $\barF_X(u)/\mu_X$ and period $g_X=\gcd\operatorname{supp}X$. Its transitions at completions are a mixture of its $T$-step powers. The residues of finite sums of service durations modulo $g_X$ form exactly the multiples of $g$. Each such residue occurs at arbitrarily large sums by repetition of a zero-residue sum. Eventual positivity at the permitted times in the finite periodic chain therefore gives irreducibility within each residue modulo $g$. The empty start selects residue zero. Conditioning the slot law on this residue gives \eqref{eq:offset} since each gap contains $X/g$ offsets in each residue.

A packet filling the place freed at this completion is delivered $C$ services later. Its delay is the sum of those fresh services minus $U_0$, and the following interdelivery time is an independent service. Including the corresponding admission and departure marks yields stationary packet averages, and \eqref{eq:first} reduces to
\[
 H_C(z)=G(z)^C\,\frac{U_T(z)}{\mu_T}\,\ep z^{-U_0}.
\]
The negative powers are canceled by the minimum degree in $G^C$. \rev{The selected residue class therefore determines the stationary law required by the empty-start convention.}

\section{Construction and Use of a Finite Clock}\label{app:linear}
The finite computation uses the ability to update a residual law in finitely many linear coordinates. We first establish the precise class and dimension, then verify that replacing physical countdowns by these coordinates preserves the queue calculation.

\subsection{Finite residual representations}
For a positive integer duration $Z$ with masses $h_k$ and PGF $J$, let $H^{[i]}=(h_{i+k})_{k\ge1}$. This is the unnormalized residual law after $i$ slots without an event. A finite linear representation must advance this row, read its first mass and reconstruct the remaining masses by linear maps.

\begin{lem}[Residual representation]\label{lem:rank}
A finite linear representation exists if and only if $J$ is rational. If $J=N/D_0$ in lowest terms, $D_0(0)=1$, the least number of coordinates is
\begin{equation}\label{eq:rank}
 d=\operatorname{rank}(h_{i+j+1})_{i,j\ge0}=\max(\deg N,\deg D_0).
\end{equation}
One can construct a row $\alpha$ and a matrix $Q$ of dimension $d$ with spectral radius below one such that
\[
 h_k=\alpha Q^{k-1}q,\qquad q=(I-Q)\one,\qquad \alpha\one=1 .
\]
\end{lem}

\begin{proof}
The span of $H^{[i]}=(h_{i+k})_{k\ge1}$ has dimension equal to the Hankel rank in \eqref{eq:rank}. Any linear realization must represent these shifts. If the rank is finite, the first linear dependence and its shifts show that the first $d$ rows form a basis, where $d$ is the rank. Normalize them by $s_i=\PP(Z>i)>0$. The left shift has a matrix $Q$ in this basis, and reading the first mass amounts to multiplying by $q=(I-Q)\one$. Thus $J(z)=z\alpha(I-zQ)^{-1}q$ for $\alpha=(1,0,\ldots,0)$. The adjugate formula bounds both reduced degrees by $d$.

Conversely, for $J=N/D_0$ let $d_*=\max(\deg N,\deg D_0)$ and $d_k=[z^k]D_0$. Equating coefficients of $D_0 J=N$ above $d_*$ shows $H^{[d_*]}=-\sum_{j<d_*}d_{d_*-j}H^{[j]}$. All later shifts satisfy the same recurrence. The rank is at most $d_*$ and hence equals $d_*$. The continuation matrix, with indices $0,\ldots,d-1$, is explicitly
\[
 Q_{i,i+1}=s_{i+1}/s_i\quad(0\le i<d-1),\qquad
 Q_{d-1,j}=-d_{d-j}s_j/s_{d-1}\quad(0\le j<d),
\]
with all other entries zero. Each normalized basis row is summable, so its shifted tail tends to zero in absolute mass. Finite dimension implies $Q^k\to0$, proving stability.

\end{proof}

\subsection{Proof of Theorem~\ref{thm:finite}}
For a row $y$ in this basis the decoded sequence satisfies
\[
 {\cal I}(y)_k=yQ^{k-1}q,\qquad
 {\cal I}(yQ)_k={\cal I}(y)_{k+1},\qquad
 {\cal I}(yq\alpha)_k={\cal I}(y)_1 h_k .
\]
The last two operations are exactly continuation and renewal. The coordinates may have either sign. They encode physical residual distributions throughout each calculation. 

For rational gaps apply these coordinates to \eqref{eq:decision}--\eqref{eq:e}, and for rational service use them as $(\beta,V,v)$ above. In either case, the sum over blocks of the decoded absolute masses is a norm. In this norm the physical stochastic or substochastic updates are contractions, since the decoded steps are exactly the countdown updates. In particular, powers of the balance matrices are bounded, and averaging from empty selects the physical law. Service or gap averages converge. For the upper triangular matrix used to evaluate \eqref{eq:b}--\eqref{eq:e}, the diagonal blocks have bounded powers and geometrically decreasing powers, respectively, giving bounded powers of the entire matrix as well.

Finally, on any finite matrix with bounded powers, a generating function is evaluated from its values at the eigenvalues and its derivatives up to one less than the corresponding Jordan block sizes. This follows by expanding powers of each Jordan block. Eigenvalues on the unit circle have only size-one blocks, since higher powers would otherwise grow without bound. Hence no boundary derivatives are needed for these matrix averages. The means used for rate normalization are separate inputs. This proves the finite reduction without interpreting signed coordinates as probabilities.

\rev{The specified empty start can also be imposed directly in a finite linear system.} For an explicit finite balance with transition matrix $P$ and initial row $x$, solve $yP=y$ with $y-x$ in the row space of $I-P$. The decomposition into the eigenspace at one and the range of $I-P$ is direct by semisimplicity. This selects the Ces\`aro limit even for periodic inputs. When both second moments are finite, one may also compute $\bar\Delta_C$ by differentiating the finite expressions at one from the left. In \eqref{eq:block} a $t$-slot upper-right block grows at most linearly at one, and its derivative grows at most quadratically. Differentiation is justified by the second moment. Equivalently, a block with the matrix repeated on its diagonal and its derivative above the diagonal evaluates the derivative by the product rule. Unit-circle Jordan blocks in this derivative calculation have size at most three. For rational service $D$ is transient, and $U_X'(1)=\E[X(X-1)]/2$ supplies the only second gap moment needed.

\subsection{The non-phase-type inputs in Section~\ref{sec:examples}}\label{app:nonphase}
\rev{The two laws in Section~\ref{sec:exactexample} have masses $h_{k+1}$ proportional to $a^k(1+b\cos(k\theta))$, where $\theta=\arccos c$ and $c=3/5$ or $5/13$. Their PGFs have three distinct poles of equal modulus, at $a^{-1}$ and $a^{-1}\exp(\pm i\theta)$. For a DPH law, some positive integer spacing makes the PGF of each residue subsequence a polynomial or a rational function with a unique nearest pole \cite[Th.~4.3]{greeuw}. Here a residue subsequence with spacing $m\ge1$ and residue $r\in\{0,\ldots,m-1\}$ is $(h_{r+1+mk})_{k\ge0}$.}

\rev{Put $\zeta=\exp(i\theta)$. If $\zeta$ were a root of unity, then $\zeta+\zeta^{-1}=2c$ would be an algebraic integer. This is impossible because $2c$ is rational and nonintegral for both examples. Consequently, for every spacing $m$, the three exponential terms in each residue subsequence have distinct bases and nonzero coefficients. Its generating function retains three distinct poles at $a^{-m}$ and $a^{-m}\exp(\pm im\theta)$, all at the same distance from zero. Thus no spacing has the required nearest-pole property, and neither law is DPH.}

\section{Probability and Mean Error Bounds}\label{app:tv}
\subsection{Proof of Proposition~\ref{thm:tv}}
\emph{Comparing transitions.}
\rev{Use $P,\sigma$ for the original admission transition kernel and its selected stationary row from Appendix~\ref{app:admit}, and $\widetilde P,\widetilde\sigma$ for the corresponding quantities under $T\wedge M$. The state $s=(n,r)$ records the resident count and residual head service just after an admission.} Embed both admission chains in the same state space. Starting at the same $s$, use the same gap crossing and fresh pairs $(T,\min(T,M))$ each time a new head is needed. Each pair disagrees with probability $\epsilon$. If $j<n$ packets finish there are $j$ new heads, including one possibly starting at the crossing boundary. If all finish there are $n$ draws, including the fresh head at reset. In the capped system the number of draws is therefore $J=n+1-n_{\rm next}$. Whether each draw is needed is known before that pair is drawn. A first discrepancy must occur among these draws. Stationarity of the capped count implies
\begin{equation}\label{eq:couple}
 \sum_s\widetilde\sigma_s\dtv(P(s,\cdot),\widetilde P(s,\cdot))
 \le\epsilon\,\widetilde{\mathbb E}^{\rm p}J=\epsilon .
\end{equation}

\emph{Comparing admission laws.}
For a column $0\le y\le\one$, set $v=U(y-(\sigma y)\one)$ with $U$ from \eqref{eq:potential}. Then $\nu v=0$ and $(I-P)v=y-(\sigma y)\one$. The entries of $v$ lie between $-H_0\sigma y$ and $H_0(1-\sigma y)$. Applying \eqref{eq:couple} to this range gives
\[
 |(\widetilde\sigma-\sigma)y|=|\widetilde\sigma(\widetilde P-P)v|\le H_0\epsilon .
\]
Thus the total variation distance of the admission laws is at most $\delta_*$.

\emph{Comparing ordinary slots.}
\rev{Since $\E[L\mid s]=\mu_Xk_s$, sampling an ordinary boundary weights the admission state $s$ proportionally to $\sigma_sk_s$. Its normalized weight in \eqref{eq:second} is therefore $\sigma_sk_s/\kappa_C$.} Each excess measure $(\sigma-\widetilde\sigma)^+$ or $(\widetilde\sigma-\sigma)^+$ has mass at most $\delta_*$. On $\{d_s>v\}$ its mass is also bounded by $\barF_T(v)$ by \eqref{eq:bound}. Summing with weights $u_v$ as in \eqref{eq:lawL}, and using $u_v\le1$ for $v\ge M$, bounds each excess after multiplication by $k_s$ by $D_M$. Divide the pointwise minimum of the two unnormalized measures by the larger total. This common submeasure of the normalized laws has mass at least $1-D_M/\max(\kappa_C,\widetilde\kappa_C)\ge1-W_M$.

Couple the weighted states accordingly. Given equality at $s$, choose the same length $t$ with probability $t l_s(t)/(\mu_X k_s)$ and the same uniform offset in $\{0,\ldots,t-1\}$. By \eqref{eq:second}, the coupled age is this shared offset plus $(B-t)^++T'$. At most $C$ fresh service pairs determine it and all agree with probability at least $(1-\epsilon)^C$. This proves \eqref{eq:tv}. Finally $D_M\le MH_0\barF_T(M)+f_T(M)\to0$ by finite mean.

\subsection{Proof of Proposition~\ref{prop:mean}}
For necessity, the delay in \eqref{eq:fresh} is at least one plus the offset to the first offer. That offset has mean $\E[X(X-1)]/(2\mu_X)$. The delay also dominates the residual service just after the decision, taken to be zero if idle. Counting residuals over service slots gives mean $\lambda_C\E[T(T+1)]/2$. Thus if either second moment is infinite, every finite-capacity mean age is infinite.

For sufficiency, use the forward admission interval of packet $i$, whose age values have exclusive upper endpoint $P_i$ defined in Appendix~\ref{app:admit}. The last renewal before the crossing is less than $d_s\le B_i$. Hence $L_i\le B_i+X_K$, where $X_K$ is the crossing gap. By \eqref{eq:bound},
\[
 P_i\le\sum_{j=0}^{C-1}T_{i-j}+X_K+T'.
\]
The total excess reward above $H=(C+2)k$ in this interval is at most $((P_i-H)^+)^2$. The square of the sum of the $C+2$ positive excesses over $k$ is at most $C+2$ times the sum of their squares. For every nonnegative $g$,
$\ep g(X_K)\le\ep\sum_{i=1}^K g(X_i)=\kappa_C\E g(X)$
because inclusion of gap $i$ is decided before it is drawn. Multiplying by $\lambda_C=1/(\mu_X\kappa_C)\le1/\mu_X$ gives $\E(\Delta_C-H)^+\le R_C(k)$. The first $H$ terms of the tail sum incur total error at most $H\delta_{C,M}$ by \eqref{eq:tv}. This proves \eqref{eq:meanerr} and finiteness of the mean.

\section{Proof of Theorem~\ref{thm:opt}}\label{app:opt}
The proof has two parts. The common lower bounds increase to a limit associated with accepting every offer. We then exhibit a finite queue with strictly smaller cost. Monotone convergence of the bounds makes the stopping inequality hold at a finite index.
If $\PP(T>X)=0$, each offer from empty completes by the next offer. For a threshold $h<t_0$ every observation violates it. We now suppose $\PP(T>X)>0$ and, for the threshold objective, $h\ge t_0$.

\subsection{The limit of the common bounds}
Index the offer process in both directions, with offer zero at the origin. Use independent marks on all offers. Iterate \eqref{eq:dam} from empty beginning $n$ offers in the past. The work at zero is nondecreasing in $n$ and in $m$. For fixed $m$ the limit has the selected stationary law because this construction has the same marginal distributions as forward iteration from empty. Interchanging the two increasing suprema shows that
\[
 Z_m\uparrow Z_\infty,\qquad
 Z_\infty=T_0^{\rm a}+
 \sup_{j\ge0}\sum_{i=-j}^{-1}(T_i^{\rm a}-X_i).
\]
Indeed on each finite path a sufficiently large cap is never reached. The empty sum is zero. Include the value $+\infty$ in this construction. By bounded or monotone convergence the bounds \eqref{eq:lbv} and \eqref{eq:lbm} tend to the corresponding costs with $Z_\infty$. Denote the limit for the chosen objective by $l_\infty$. It suffices to find a single finite $C$ with $c_C<l_\infty$.

For comparisons, use the finite queue under stationary offer sampling. Superscript $\mathrm a$ denotes a typical offer. In the reset case of Appendix~\ref{app:exist}, a reset occurs at positive frequency in each time direction. The queue can be coupled with the uncapped workload by using the same offered marks. Since at a reset the finite queue has no earlier work, induction from the preceding reset gives
\begin{equation}\label{eq:surplus}
 Z_{\infty,i}\ \ge\ W_{C,i}+t_0\one_{\{\text{offer }i\text{ refused}\}} .
\end{equation}
The uncapped system adds a fresh mark even at a refusal. In this coupling the input sequence at offer epochs has the original i.i.d. law. Equivalently one can start the finite queue empty, use a stationary infinite past for the uncapped system, and average the comparison over offer indices.

If $\PP(X>t_0)=0$, $X\le t_0\le T$ almost surely. The positive probability of $T>X$ then implies $\mu_T>\mu_X$, so the strong law gives $Z_\infty=\infty$ almost surely. For the mean the strict comparison follows from the finite mean in \eqref{eq:remainder}. For the deadline, at least a fraction $\lambda_1\PP(T=t_0)>0$ of boundaries display age $t_0$ just after a delivery at capacity one. Hence $V_1(h)<1=l_\infty$. For the remainder of the proof assume $\PP(X>t_0)>0$.

\subsection{Strict comparison for a deadline}
To exhibit such a capacity, fix $C=\lceil h/t_0\rceil$. If offer $i+1$ is refused, the work just before it is at least $1+(C-1)t_0$. Consequently even the delay in \eqref{eq:ideal} is at least $1+Ct_0>h$. Thus the probability of meeting $h$ is exactly the success probability computed with $W_{C,i}$ in place of $Z_m$ in \eqref{eq:lbv}. It is at least that in the uncapped comparison by \eqref{eq:surplus}.

To obtain strictness choose atoms $x<t$ of $X,T$ and an atom $y>t_0$ of $X$. Start at an offer finding the finite queue empty. Impose $N$ consecutive pairs of offered mark and following gap equal to $(t,x)$, followed by $R$ pairs equal to $(t_0,y)$. Choose $R$ first, then $N$, so that
\[
 R(y-t_0)\ge Ct,\qquad N(t-x)-R(y-t_0)>h-t_0 .
\]
The finite workload is at most $Ct$ after the first run and is zero just before the next offer after both runs. The uncapped workload at that boundary exceeds $h-t_0$. All these requirements have positive probability under offer sampling. On $T'=t_0$ the offset zero succeeds only in the finite system. Its contribution to the difference in the expected number of successful offsets is strictly positive. Therefore $V_C(h)<l_\infty$.

\subsection{Strict comparison for the mean}
Let $\epsilon_C=1-\mu_X\lambda_C$ be the refusal probability at an offer. It is positive for each finite $C$. In a long run of pairs $(t,x)$ with $t>x$, at most $\lfloor(N-1)x/t\rfloor$ of the $N$ new packets could finish by the last offer. For large enough $N$ accepting all of them would exceed capacity.

Write $j_C^0=\E J_C^0$ under ordinary sampling and $m_C=1+(C-1)t_0$. At a refusal the post-offer workload is at least $m_C$. By \eqref{eq:surplus}, for every next gap $X_i\le m_C$ the uncapped system has at least $t_0$ more slots of unfinished work at the end of that gap. Since the gap is fresh, summing over its $X_i$ observation boundaries gives
\begin{equation}\label{eq:gain}
 l_\infty-j_C^0\ge t_0\epsilon_C\alpha_C,\qquad
 \alpha_C=\frac{\E[X\one_{\{X\le m_C\}}]}{\mu_X}.
\end{equation}
The inequality also holds if $l_\infty$ is infinite, since $j_C^0\le\bar\Delta_C<\infty$.

It remains to bound the cost of waiting for another offer. Suppose offer $i$ is refused, with head residual $r$ and total work $w\ge r+(C-1)t_0$. Let $L^*$ be the first future renewal offset at least $r$. Each observation in the preceding gap has the same extra delay $(L^*-w)^+$ above \eqref{eq:ideal}. A renewal at $v<r$ contributes positive excess precisely when its following gap extends beyond $w$. Any such gap is the unique crossing gap. Thus, given the history and resident work at refusal,
\begin{equation}\label{eq:overshoot}
 \E[(L^*-w)^+\mid r,w,\text{refusal}]
 =\sum_{v=0}^{r-1}u_v f_X(w-v)
 \le \Gamma_C,\qquad \Gamma_C=\sum_{j\ge m_C}f_X(j).
\end{equation}
To average over time, weight the refusal by the preceding gap $X_{i-1}$. Given the post-offer state at $i-1$, refusal at $i$ requires that state to be full and $X_{i-1}$ to be strictly less than its head residual. For each fixed residual $r$, $\E[X\one_{\{X<r\}}]\le\mu_X\PP(X<r)$ because truncation from above cannot increase a conditional mean. Averaging this inequality over the preceding queue state gives $\ea[X_{i-1}\one_{\{\text{offer }i\text{ refused}\}}]\le\mu_X\epsilon_C$, and
\[
 \bar\Delta_C-j_C^0\le\epsilon_C\Gamma_C,\qquad
 l_\infty-\bar\Delta_C\ge\epsilon_C(t_0\alpha_C-\Gamma_C).
\]
Now $\alpha_C\to1$ and $\Gamma_C\to0$ since $\sum_{j\ge0} f_X(j)=\E[X(X+1)]/2<\infty$. This proves the strict comparison for some fixed finite $C$. In both objectives $l_K\uparrow l_\infty$ then yields \eqref{eq:stopall} at some $K>C$. Lemma~\ref{lem:cap} excludes all $C'\ge K$.

\section{The Geometric Capacity Rule}\label{app:geom}
\subsection{Computing several capacities for Bernoulli offers}\label{sec:scalar}
When offers occur independently with probability $p\in(0,1)$ per slot, the arrival clock has one phase. \rev{Set $b=1-p$. The sequences $s_j$ and $B_j^\circ(z)$ below are unnormalized departure masses and new-packet transforms. The same sequences serve every capacity; retaining the first $C$ terms and normalizing them gives $\pi_j$ and $b_j$ in \eqref{eq:scalar2}.}
\begin{cor}[Bernoulli offers]\label{cor:bern}
Start with $s_0=1$ and $B_0^\circ(z)=G(z)$. For $j\ge0$, compute
\begin{align}
 s_{j+1}&=\frac{s_j-B_j^\circ(b)/b}{G(b)},&
 B_{j+1}^\circ(z)&=p\,\frac{B_j^\circ(z)-zs_j+zs_{j+1}G(z)}{z-b}.\label{eq:scalar}
\end{align}
At $z=b$ use the removable value. For capacity $C$ set $S_C^\circ=\sum_{j<C}s_j$. In \eqref{eq:back}--\eqref{eq:monitor} use, for $0\le j<C$,
\begin{equation}\label{eq:scalar2}
 \pi_j=s_j/S_C^\circ,\quad b_j=B_j^\circ/S_C^\circ,\qquad
 d_j(z)=\begin{cases} b_j(bz)/b,&j<C-1,\\ b_j(z),&j=C-1.\end{cases}
\end{equation}
Here $\ell(z)=b/(1-bz)$ and $\lambda_C=S_C^\circ/(\mu_T S_C^\circ+b/p)$.
\end{cor}
\begin{proof}
An admission behind $j$ residents crosses from $j$ to $j+1$ and a departure leaving $j$ crosses back. The counts differ by at most one over any interval, so $b_j(1)=\pi_j$. A packet admitted behind $j<C-1$ with $t$ service slots remaining, including its admission slot, remains last with probability $b^{t-1}$. This gives \eqref{eq:scalar2}. From \eqref{eq:back} at one, for $j<C-1$,
$\pi_j=b_j(b)/b+\pi_{j+1}G(b)$. Also $b_0=\pi_0G$.

For $j<C-1$, the next admission behind $j+1$ during the same service contributes
$\sum_{x=1}^{t-1}pb^{x-1}z^{t-x}=p(z^t-zb^{t-1})/(z-b)$.
Alternatively the service starts with $j+1$ packets and sees its first offer. For a service of length $t$ this contributes $\sum_{x=0}^{t-1}pb^xz^{t-x}=pz(z^t-b^t)/(z-b)$. Combining the two cases gives
\[
 b_{j+1}(z)=\frac{p}{z-b}
 \{b_j(z)-zb_j(b)/b+\pi_{j+1}z[G(z)-G(b)]\}.
\]
Substitution of the balance and division by $\pi_0>0$ prove \eqref{eq:scalar}. The numerator vanishes at $b$. Here $\pi_0>0$ because an arbitrarily long gap has positive probability and clears any fixed finite amount of work. Normalization completes the proof.
\end{proof}

Each step consumes one Taylor coefficient at $b$. At a fixed $z\in(0,1)$, computing all capacities through $K$ takes $O(K^2)$ arithmetic and $O(K)$ working storage given $\mu_T$, $G(z)$, $G(bz)$ and the coefficients of $G$ at $b$ through order $K-1$. Indeed one can keep a shrinking array of Taylor coefficients and evaluate \eqref{eq:back} separately for each capacity.

\subsection{Derivation of the mixture and stopping rule}
\begin{proof}[Proof of Proposition~\ref{prop:geom}]
\rev{Apply Corollary~\ref{cor:bern} with $b=1-p$ and geometric service, for which $a=1-\gamma$.} Substitution of $G(z)=\gamma z/(1-az)$ in \eqref{eq:scalar} gives $s_j=r^j$ and $B_j^\circ=r^jG$ by induction. Thus
\[
 S_C^\circ a_0(z)=\sum_{j=0}^{C-1}r^jG(z)^{j+1},\qquad
 S_C^\circ e_0(z)=\sum_{j=0}^{C-2}\frac{r^j G(bz)^{j+1}}b+
          (rG(bz))^{C-1}G(z)=G(z).
\]
The last equality uses $G(bz)/b=G(z)(1-rG(bz))$. Multiplying numerator and denominator of \eqref{eq:monitor} by $p S_C^\circ$ gives \eqref{eq:mix}, since $U_T=G/(\gamma z)$ and $F=pz/(1-bz)$.

Adding a place averages the old violation probability with $\PP(D_{C+1}>h)$. These added costs increase with $C$ until they reach one, so after the first nondecrease no further step can improve the value. The comparison succeeds by $C=h$. If $p\ge\gamma$, $X$ is stochastically no larger than $T$, so $D_*$ and $D_1$ are both stochastically bounded by $D_2$.
\end{proof}

\rev{When $p<\gamma$, the limit of \eqref{eq:mix} as $C\to\infty$ is the stationary age law of the infinite queue. To identify this limit, couple all queues by common offers and offered service marks. The stable infinite queue has empty-system regeneration cycles of finite mean length, and every finite queue is empty whenever the infinite queue is empty. On each cycle, all sufficiently large capacities accept every offer. Equation~\eqref{eq:fresh} and dominated convergence for bounded indicators over the cycle therefore give convergence of the stationary age laws. Since $r<1$, the limiting mixture has summable weights, and its mean is obtained by summing the means of its components.}

\subsection{Location of the first crossing}
\begin{proof}[Proof of Theorem~\ref{thm:geo}]
Let $B_{N,k}=\PP(\Bin(N,\gamma)=k)$. The event $D_n>h$ means that at most $n$ successes occurred in $N$ trials. Thus $d_n:=\PP(D_n>h)=\sum_{k=0}^n B_{N,k}$, with out-of-range masses set to zero. After the second success retain each subsequent success independently with probability $p/\gamma$. The additional waiting time from the second success to the first retained success has law $X$. Conditioning on the total number of successes gives
\[
 d_*:=\PP(D_*>h)=d_1+\sum_{k=2}^N\eta^{k-2}B_{N,k}.
\]
Subtract $d_1$ from each cost in \eqref{eq:stop} and collect coefficients. The first successful comparison is exactly the first $C$ for which
\begin{equation}\label{eq:crossgeom}
 \sum_{k=2}^{C+1}Z_{k-1}B_{N,k}\ \ge\
 b(d_*-d_1)=\frac b{\eta^2}\{b^N-a^N-N(\gamma-p)a^{N-1}\}.
\end{equation}

The right side is asymptotic to $b^{N+1}/\eta^2$. On $[0,\gamma]$, $I$ decreases from $-\log a$ to zero, giving the stated $c$. Consider integer endpoints $K=C+1=cN+O(\log N)$. The ratios $B_{N,k-1}/B_{N,k}=ak/(\gamma(N-k+1))$ for $k\le K$ are eventually bounded by a constant below one, and tend to $\exp(-\ell_*)$ a fixed distance below $K$. Since $Z_j\to b/\eta$, summing backward from $K$ by dominated convergence gives
\[
 \sum_{k=2}^K Z_{k-1}B_{N,k}
 \sim \frac{b}{\eta(1-\exp(-\ell_*))}
       \frac{\exp\{-NI(K/N)\}}{\sqrt{2\pi N c(1-c)}} .
\]
Here the last mass uses Stirling's formula. Taylor expansion yields $-NI(K/N)=N\log b+\ell_*(K-cN)+o(1)$. At integer points a sufficiently large constant on either side of $cN+(\log N)/(2\ell_*)$, the ratios of the two sides of \eqref{eq:crossgeom} bracket one. Monotonicity in $K$ proves the capacity estimate.

Finally $d_*\sim b^N/\eta^2$ and $d_n=o(b^N)$ for each fixed $n$. The estimate at the crossing gives $d_{C_h}=O(b^N)$. Since $\sum_n w_n<\infty$, dominated convergence yields $\sum_{n\le C_h}w_nd_n=o(b^N)$. Equation~\eqref{eq:mix} now proves the minimum value.
\end{proof}

\section{Proof of Theorem~\ref{thm:heavy}}\label{app:heavy}
The proof compares a lower bound valid at every capacity with an upper bound at one place. Before making that comparison, we verify the stated example of the tail assumption. If $b_h$ is regularly varying with negative index, long-tailedness follows directly. For fixed $k$ and $0<\delta<1/2$, a sum exceeding $h$ with no term above $(1-\delta)h$ has at least two terms above $\delta h/k$. Independence and regular variation bound its probability by $O(b_h^2)$. Comparing with the maximum and then letting $\delta$ decrease to zero gives the required subexponential equivalent.

\subsection{Where blocking enters the violation probability}\label{sec:split}
At an arbitrary offer, successful or otherwise, let $A_C^*$ denote the age of the newest resident just after the decision. It is zero on acceptance. Write $\pa$ and $\ea$ for probability and expectation sampled once per offer. Among the offers from $A_i$ up to but excluding $A_{i+1}$, the offsets are precisely the renewals $v<d_{s_i}$. At such an offer the newest packet has age $v$. Therefore
\begin{equation}\label{eq:refusal}
 \pa(A_C^*=v)=\frac{u_v\pp(d_s>v)}{\kappa_C}\le\barF_T(v).
\end{equation}
The inequality follows from \eqref{eq:bound} and $u_v\le1$.

\rev{Let $X_e$ be the forward offset to the next offer at an ordinary boundary, allowing zero. Its mass at $j\ge0$ is $\barF_X(j)/\mu_X$.} Use independent copies of $X_e,T'$ and $A_C^*$ in distributional sums below. Define
\begin{equation}\label{eq:correction}
 K_C(z)=G(z)\ea z^{A_C^*},\qquad
 J_C(z)=\lambda_C G(z)\ep\!\left[[L]_z[(B-L)^+]_z\right].
\end{equation}
\rev{The factor $[(B-L)^+]_z$ restricts $J_C$ to intervals in which the next admission occurs before the preceding admitted packet is delivered. This is the unfinished-work contribution separated by the following identity.}

\begin{lem}[Effect of unfinished work]\label{prop:split}
For every finite capacity,
\begin{align}
 H_C(z)&=K_C(z)U_X(z)/\mu_X-(1-z)J_C(z),\label{eq:split}\\
 V_C(h)&=\PP(T'+A_C^*+X_e>h)+[z^h]J_C(z).\label{eq:tail}
\end{align}
The correction has nonnegative coefficients and is zero at $C=1$.
\end{lem}
\begin{proof}
Partition $[L]_z$ at the renewal offsets $v<d_s$. Each contributes $z^v[X_{\rm next}]_z$ with a fresh gap. Thus $\ep[L]_z=\kappa_C U_X(z)\ea z^{A_C^*}$. Expand $z^{(B-L)^+}=1-(1-z)[(B-L)^+]_z$ in \eqref{eq:second}. This proves \eqref{eq:split}. Taking coefficients of $(1-H_C(z))/(1-z)$ proves \eqref{eq:tail}. At capacity one the system clears before the next admission.
\end{proof}

\subsection{A common lower bound}
At an ordinary boundary let $A_0$ be the offset to the next offer, including zero, and let $R$ be the residual service just after the offer decision, zero when idle. Each of $A_0\ge h$ and $R>h$ implies $J(0)>h$ in \eqref{eq:fresh}. Counting offsets within gaps and services gives probabilities $\lambda_a f_X(h)$ and $\lambda_C f_T(h)$. To bound the intersection, sum over services starting $j\ge0$ slots ago. Given the arrival process and all marks before that service, its start is determined without its own mark, which exceeds $h+j$ with probability $\barF_T(h+j)$. Dropping the start indicator after conditioning gives
\begin{equation}\label{eq:lower}
 V_C(h)\ge\lambda_a f_X(h)+\lambda_C f_T(h)-\lambda_a f_X(h) f_T(h).
\end{equation}
Separately $V_C(h)\ge\lambda_C f_T(h)$.

Throughput is nondecreasing in $C$. Couple queues from empty by common offers and marks in admission order. Admission $i$ occurs at the first offer strictly after admission $i-1$ and at or beyond departure $i-C$, omitting unavailable constraints. The delivery time is the larger of admission $i$ and departure $i-1$, plus the common service. Induction makes both times no later at larger capacity. Taking long-run rates proves the assertion.

\subsection{The matching upper bound at one place}
By \eqref{eq:tail}, $\Delta_1$ is distributed as the independent sum $T'+A_1^*+X_e$. For $w_v=\barF_T(v)$, \eqref{eq:refusal} gives
\[
 \pa(A_1^*>h)=\kappa_1^{-1}\sum_{v>h}u_v w_v .
\]
Let $d=\gcd\operatorname{supp}X$. The arithmetic renewal theorem \cite{feller} gives $u_{kd}\to d/\mu_X$, with $u_v=0$ off the lattice. Replacing $u_{kd}$ by this limit costs at most $f_T(h+1)\sup_{kd>h}|u_{kd}-d/\mu_X|$. Grouping $v>h$ into successive blocks of $d$ integers and summing the decreases of $w_v$ gives
\[
 \left|d\sum_{kd>h} w_{kd}-f_T(h+1)\right|\le(d-1)w_{h+1}.
\]
Both $\barF_T(h)$ and $\barF_X(h)$ are bounded by $m(b_h-b_{h+1})=o(b_h)$. Thus $\pa(A_1^*>h)=\lambda_1 f_T(h)+o(b_h)$, while $\PP(X_e>h)=f_X(h+1)/\mu_X$.

For $j\ge1$ each of the three summands has mass at $j$ at most $m(b_{j-1}-b_j)$. Split according to which summands are positive. The event that the sum exceeds $h$ but its maximum does not has probability $o(b_h)$, since for two or three independent reference variables both the sum and maximum have tail asymptotic to their number times $b_h$. Independence makes the overlap of two individual tails $O(b_h^2)$. Adding the tails proves the upper estimate. The product in \eqref{eq:lower} is $o(b_h)$ uniformly in $C$, giving \eqref{eq:heavy}.

\subsection{Strict optimality}
Suppose $f_X=O(f_T)$. Then $T$ is unbounded and $b_h$ is comparable to $f_T(h)$. If $\lambda_2>\lambda_1$, the extra term $(\lambda_2-\lambda_1)f_T(h)$ in \eqref{eq:lower} dominates the errors for every $C\ge2$ simultaneously.

To verify strictness when $\PP(X>t_0)>0$, write $k(d)=\sum_{v<d}u_v$. At capacity two, $d_{s_i}\le T_{i-1}$, whereas $\kappa_1=\E k(T_{i-1})$. Choose atoms $x<t$ of $X,T$ respectively. With positive packet probability, admission $i-1$ is a reset with service $t$ followed by gap $x$. Then $d_{s_i}=t-x$. The interval $[t-x,t)$ contains a positive multiple of $x$, with positive renewal mass. Hence $\kappa_2<\kappa_1$.

In the remaining regime $X\le\min\operatorname{supp}T$, $\lambda_2=1/\mu_T$ by Appendix~\ref{app:exist}. Equality with $\lambda_1$ requires zero renewal overshoot at $T$. For any service atom, repeating the smallest gap $x$ forces that atom to be a multiple of $x$. A larger gap replacing the final $x$ would overshoot. Thus equality requires $X=x$ deterministically and $T\in x\mathbb N$ almost surely.

\rev{In this aligned case the throughputs agree, so we establish strictness by comparing ages directly.} All queues from empty have common service starts $S_i=\sum_{j<i}T_j$ under common admission-index marks, starting with $S_1=0$. At capacity one packet $i$ enters at $S_i$. For $i\ge2$ and $C\ge2$ it enters by $S_{i-1}+x$, since admission $i-1$ and departure $i-C$ have occurred by $S_{i-1}$. During $[S_{i+1},S_{i+2})$ the age at offset $j$ is therefore at least $T_i+j+T_{i-1}-x$. Averaging the slot rewards gives stochastic domination of $T'+T_e+T''-x$, where all terms are independent, $T',T''$ have law $T$ and $T_e$ has mass $\barF_T(j)/\mu_T$. At capacity one the age law is $T'+T_e$. This law has positive mass at every integer $h\ge\min\operatorname{supp}T$ since $T$ is unbounded. Also $\PP(T''>x)>0$. The domination is therefore strict in tail probability at every such $h$.

\section{Proof of Theorem~\ref{thm:gap}}\label{app:gap}
Write $v(h)=\barF_X(h)$. We first control the effect of unfinished work uniformly over capacities. All workload comparisons in this appendix use common service marks attached to \emph{offers}. Discarding the work of a refused packet can only decrease total workload.

\subsection{A common bound on workload}
Let $W_C$ be the work immediately after a typical offer, with unstarted requirements included. The corresponding infinite queue has negative mean increment $\E(T-X)<0$. Its stationary pre-offer workload has the law of
\[
 M_\infty=\sup_{n\ge0}\sum_{i=1}^n (T_i-X_i).
\]
Indeed, iteration of the recursion $w\mapsto (w+T-X)^+$ from the infinite past gives the supremum, finite by the strong law. Starting the finite system empty and the infinite system in stationarity gives $W_C\le_{\rm st} M_\infty+T$ by slotwise comparison and offer averaging.

We claim $\PP(M_\infty>h)=o(v(h))$. \rev{We construct a dominating random walk whose increments still have negative mean and whose integrated right tail is regularly varying with an arbitrarily small leading coefficient. This permits a tail estimate for its supremum even when the service tail itself is irregular.} Let $Q_0$ be a nonnegative integer with $\PP(Q_0>j)=v(j)/(j+1)$ for $j\ge0$. For independent copies of $Y=T-X$ and $Q_0$, replace $Y$ by $\max(Y,Q_0)$ with independent probability $\delta$, leaving it unchanged otherwise. The resulting i.i.d. increments $Y_\delta$ dominate $Y$. Moreover, $\E Y_\delta=\E Y+\delta\E(Q_0-Y)^+$, with finite added expectation. Hence the mean remains negative for all sufficiently small $\delta>0$. Their integrated right tail satisfies
\[
 \delta f_{Q_0}(h)\le\E(Y_\delta-h)^+\le\delta f_{Q_0}(h)+f_T(h),
 \qquad f_{Q_0}(h)\sim v(h)/\alpha ,
\]
by Karamata summation \cite{regular}. It is therefore regularly varying of index $-\alpha$ and subexponential. Veraverbeke's theorem in \cite[Th.~1(ii)]{zachary} applies to these integrable negative-drift increments. The integer sum here equals the integrated real survival function at integer thresholds. Monotonicity between successive integers extends the equivalent to real thresholds. Comparing suprema gives
\[
 \limsup_{h\to\infty}\frac{\PP(M_\infty>h)}{v(h)}
 \le \frac{\delta}{\alpha|\E Y_\delta|}.
\]
Letting $\delta$ decrease to zero proves the claim. Since $\barF_T(h)\le f_T(h)=o(v(h))$, a split at $h/2$ yields $\sup_C\pa(W_C>h)=o(v(h))$.

\subsection{The correction is uniformly negligible}
The coefficient of $z^h$ in $z^{T'}[L]_z[(B-L)^+]_z$ is at most $L\one_{\{T'+B>h\}}$. Split $L$ into its raw gaps. At a renewal offset $j<d_s$ the newest packet has age $j$ and total work is $B-j$. Conditional on reaching this offset and on the resident marks, the next gap still has mean $\mu_X$. The next admitted mark $T'$ is independent. Summing over offsets and using $\lambda_C\mu_X\kappa_C=1$ yields
\begin{equation}\label{eq:work}
 [z^h]J_C(z)\le\lambda_C\ep[L\one_{\{T'+B>h\}}]
    =\pa(T'+A_C^*+W_C>h).
\end{equation}
Here $A_C^*$ and $W_C$ are sampled jointly. By \eqref{eq:refusal}, $\pa(A_C^*>h)\le f_T(h+1)$. Splitting the event in \eqref{eq:work} at three equal parts gives $o(v(h))$ uniformly by regular variation.

\subsection{The remaining shift}
\rev{Put $S_C=T'-1+A_C^*$ using independent variables as in \eqref{eq:tail}, with the subscript recording the capacity dependence.} Then
\[
 \mu_X\PP(T'+A_C^*+X_e>h)=\E f_X((h-S_C)^+).
\]
We have $\sup_C\PP(S_C>h)=o(v(h))$ by the preceding bounds. \rev{The family $(S_C)_{C\ge1}$ is uniformly integrable since this common tail bound is summable.} For fixed $s$, the ratio
\[
 \frac{f_X((h-s)^+)-f_X(h)}{v(h)}
\]
converges to $s$ by telescoping. For $s\le h/2$ it is at most $s\,v(\lfloor h/2\rfloor)/v(h)$, bounded by a constant times $s$. For $S_C>h/2$ the expected ratio is at most $\mu_X\PP(S_C>h/2)/v(h)=o(1)$ uniformly. Truncating first at a fixed $s$ and then sending the truncation to infinity proves the uniform expansion \eqref{eq:gap}.

A rejection requires pre-offer workload at least $C$. Its probability is bounded by $\PP(M_\infty\ge C)$, so $A_C^*\to0$ in probability as $C\to\infty$. Uniform integrability gives $\ea A_C^*\to0$. Taking the infimum in the uniform expansion proves \eqref{eq:gapinf}. If $\PP(T>X)>0$, choose atoms $x<t$ of $X,T$. During a run of $N$ offers spaced $x$ apart, all with marks $t$, at most $\lfloor(N-1)x/t\rfloor$ of those offers can finish by the last offer. For large $N$ accepting all of them would exceed any fixed $C$. The run has positive probability, so the stationary refusal probability is positive. Thus $\ea A_C^*>0$ at every fixed $C$. Its minimum over a finite set is positive, which proves both implications in \eqref{eq:iff}.



\begingroup\small
\begin{thebibliography}{99}
\setlength{\itemsep}{.2em}
\bibitem{survey}
R.~D. Yates, Y.~Sun, D.~R. Brown III, S.~K. Kaul, E.~Modiano, and S.~Ulukus,
``Age of information: An introduction and survey,''
\emph{IEEE J. Sel. Areas Commun.}, vol.~39, no.~5, pp.~1183--1210, 2021.

\bibitem{inoue}
Y.~Inoue, H.~Masuyama, T.~Takine, and T.~Tanaka,
``A general formula for the stationary distribution of the age of information and its application to single-server queues,''
\emph{IEEE Trans. Inf. Theory}, vol.~65, no.~12, pp.~8305--8324, 2019.

\bibitem{kosta}
A.~Kosta, N.~Pappas, A.~Ephremides, and V.~Angelakis,
``The age of information in a discrete time queue: Stationary distribution and non-linear age mean analysis,''
\emph{IEEE J. Sel. Areas Commun.}, vol.~39, no.~5, pp.~1352--1364, 2021.

\bibitem{soysal}
A.~Soysal and S.~Ulukus, ``Age of information in G/G/1/1 systems: Age expressions, bounds, special cases, and optimization,''
\emph{IEEE Trans. Inf. Theory}, vol.~67, no.~11, pp.~7477--7489, 2021.

\bibitem{champati}
J.~P. Champati, H.~Al-Zubaidy, and J.~Gross, ``On the distribution of AoI for the GI/GI/1/1 and GI/GI/1/2$^*$ systems: Exact expressions and bounds,''
in \emph{Proc. IEEE INFOCOM}, 2019, doi: \mbox{\href{https://doi.org/10.1109/INFOCOM.2019.8737474}{10.1109/INFOCOM.2019.8737474}}.

\bibitem{kesidis}
G.~Kesidis, T.~Konstantopoulos, and M.~A. Zazanis, ``Age of information using Markov-renewal methods,''
\emph{Queueing Syst.}, vol.~103, pp.~95--130, 2023.

\bibitem{zhang}
J.~Zhang, ``Discrete packet management: Analysis of age of information of discrete time status updating systems,''
\href{https://arxiv.org/abs/2204.13333}{arXiv:2204.13333}, 2022.

\bibitem{xu25}
H.~Xu, J.~Zhang, H.~Sun, D.~Cao, and Y.~Xu, ``Discrete age analysis of Ber/G/1/1 queues: Exact expressions and optimization,''
in \emph{Proc. IEEE Inf. Theory Workshop}, 2025, pp.~1--6, doi: \href{https://doi.org/10.1109/ITW62417.2025.11240486}{10.1109/ITW62417.2025.11240486}.

\bibitem{zhang26}
J.~Zhang, H.~Xu, D.~Cao, Y.~Xu, M.~Chen, and C.~Lin,
``On discrete age of information of status updating system with general packet arrival processes,''
\href{https://arxiv.org/abs/2601.09302v1}{arXiv:2601.09302v1}, 2026.

\bibitem{akar}
N.~Akar, O.~Do\u{g}an, and E.~U. Atay, ``Finding the exact distribution of (peak) age of information for queues of PH/PH/1/1 and M/PH/1/2 type,''
\emph{IEEE Trans. Commun.}, vol.~68, no.~9, pp.~5661--5672, 2020.

\bibitem{akar21}
N.~Akar and O.~Do\u{g}an, ``Discrete-time queueing model of age of information with multiple information sources,''
\emph{IEEE Internet Things J.}, vol.~8, no.~19, pp.~14531--14542, 2021.

\bibitem{maier}
R.~S. Maier and C.~A. O'Cinneide, ``A closure characterisation of phase-type distributions,''
\emph{J. Appl. Probab.}, vol.~29, no.~1, pp.~92--103, 1992.

\bibitem{greeuw}
S.~Greeuw, ``On the relation between matrix-geometric and discrete phase-type distributions,''
M.Sc. thesis, Technical Univ. Denmark, Kgs. Lyngby, Denmark, 2009.

\bibitem{berstel}
J.~Berstel and C.~Reutenauer, \emph{Noncommutative Rational Series with Applications}. Cambridge Univ. Press, 2011, chs.~1--2.

\bibitem{finite}
G.~Ha{\ss}linger, ``A polynomial factorization approach to the discrete time GI/G/1/(N) queue size distribution,''
\emph{Perform. Eval.}, vol.~23, no.~3, pp.~217--240, 1995.

\bibitem{herrmann}
C.~Herrmann, ``The complete analysis of the discrete time finite DBMAP/G/1/N queue,''
\emph{Perform. Eval.}, vol.~43, nos.~2--3, pp.~95--121, 2001.

\bibitem{lindley}
N.~Akar, ``A matrix analytical method for the discrete time Lindley equation using the generalized Schur decomposition,''
in \emph{Proc. Workshop Tools Solving Structured Markov Chains (SMCTools)}, 2006, doi: \href{https://doi.org/10.1145/1190366.1190377}{10.1145/1190366.1190377}.

\bibitem{kam}
C.~Kam, S.~Kompella, G.~D. Nguyen, J.~E. Wieselthier, and A.~Ephremides,
``Controlling the age of information: Buffer size, deadline, and packet replacement,''
in \emph{Proc. IEEE MILCOM}, 2016, pp.~301--306.

\bibitem{entropy}
J.~Zhang and Y.~Xu, ``Age analysis of status updating system with probabilistic packet preemption,''
\emph{Entropy}, vol.~24, no.~6, Art.~no.~785, 2022.

\bibitem{endpoint}
J.~Zhang and Y.~Xu, ``On discrete age of information of infinite size status updating system,''
\href{https://arxiv.org/abs/2204.11532}{arXiv:2204.11532}, 2022.

\bibitem{feller}
W.~Feller, \emph{An Introduction to Probability Theory and Its Applications}, vol.~I, 3rd ed. Wiley, 1968, ch.~XIII, Sec.~3, Th.~3.

\bibitem{regular}
N.~H. Bingham, C.~M. Goldie, and J.~L. Teugels, \emph{Regular Variation}.
Cambridge Univ. Press, 1987.

\bibitem{zachary}
S.~Zachary, ``A note on Veraverbeke's theorem,''
\emph{Queueing Syst.}, vol.~46, pp.~9--14, 2004. Also available as \href{https://arxiv.org/abs/1410.8551}{arXiv:1410.8551}.

\end{thebibliography}
\endgroup
\end{document}